\documentclass[twocolumn]{aastex631}

\usepackage{epsfig}
\usepackage{graphicx}
\usepackage{tabularx}
\usepackage{float}
\usepackage{placeins}
\usepackage{mathtools}
\usepackage{pgf}
\usepackage{ulem}
\usepackage{lipsum}
\usepackage{enumitem}
\usepackage{booktabs}
\usepackage{array}

\usepackage[T1]{fontenc}

\usepackage{amssymb}
\usepackage{hyperref}
\usepackage{tikz}
\usepackage{blindtext}
\usepackage{natbib}

\usepackage{multirow} 

\shorttitle{Science Performance of the INO Telescope: Results from Commissioning}
\shortauthors{Khosroshahi  et al.}

\begin{document}

\title{Science Performance of the INO340 Telescope: Results from the Commissioning Phase}

\email{atefeh@ipm.ir}

\author{Habib Khosroshahi}
\affiliation{School of Astronomy, Institute for Research in Fundamental Sciences (IPM), P.O. Box 1956836613, Tehran, Iran}
\affiliation{Iranian National Observatory (INO), Institute for Research in Fundamental Sciences (IPM), P.O. Box 1956836613, Tehran, Iran}

\author{Atefeh Javadi}
\affiliation{School of Astronomy, Institute for Research in Fundamental Sciences (IPM), P.O. Box 1956836613, Tehran, Iran}
\affiliation{Iranian National Observatory (INO), Institute for Research in Fundamental Sciences (IPM), P.O. Box 1956836613, Tehran, Iran}

\author{Hamidreza Mahani}
\affiliation{School of Astronomy, Institute for Research in Fundamental Sciences (IPM), P.O. Box 1956836613, Tehran, Iran}
\affiliation{Iranian National Observatory (INO), Institute for Research in Fundamental Sciences (IPM), P.O. Box 1956836613, Tehran, Iran}

\author{Masoud Bidar}
\affiliation{Iranian National Observatory (INO), Institute for Research in Fundamental Sciences (IPM), P.O. Box 1956836613, Tehran, Iran}

\author{Hamed Altafi}
\affiliation{Iranian National Observatory (INO), Institute for Research in Fundamental Sciences (IPM), P.O. Box 1956836613, Tehran, Iran}
\affiliation{Department of Physics, Isfahan University of Technology, Isfahan 84156-83111, Iran}

\author{ Hengameh Shalchian}
\affiliation{Iranian National Observatory (INO), Institute for Research in Fundamental Sciences (IPM), P.O. Box 1956836613, Tehran, Iran}

\author{Ramin Shomali}
\affiliation{Iranian National Observatory (INO), Institute for Research in Fundamental Sciences (IPM), P.O. Box 1956836613, Tehran, Iran}

\author{Tayebeh Shokatpour}
\affiliation{Iranian National Observatory (INO), Institute for Research in Fundamental Sciences (IPM), P.O. Box 1956836613, Tehran, Iran}

\author{Mohammadreza Rostamian}
\affiliation{Iranian National Observatory (INO), Institute for Research in Fundamental Sciences (IPM), P.O. Box 1956836613, Tehran, Iran}

\author{Ruhollah Sadeghi-Amin}
\affiliation{Iranian National Observatory (INO), Institute for Research in Fundamental Sciences (IPM), P.O. Box 1956836613, Tehran, Iran}

\author{Reza Ravanmehr}
\affiliation{Iranian National Observatory (INO), Institute for Research in Fundamental Sciences (IPM), P.O. Box 1956836613, Tehran, Iran}

\author{Ayatollah Karimzadeh}
\affiliation{Iranian National Observatory (INO), Institute for Research in Fundamental Sciences (IPM), P.O. Box 1956836613, Tehran, Iran}

\author{Hooshdad Jenab}
\affiliation{Iranian National Observatory (INO), Institute for Research in Fundamental Sciences (IPM), P.O. Box 1956836613, Tehran, Iran}

\author{Alireza Behnam}
\affiliation{Iranian National Observatory (INO), Institute for Research in Fundamental Sciences (IPM), P.O. Box 1956836613, Tehran, Iran}

\author{Soroush Shakeri}
\affiliation{Department of Physics, Isfahan University of Technology, Isfahan 84156-83111, Iran}
\affiliation{Iranian National Observatory (INO), Institute for Research in Fundamental Sciences (IPM), P.O. Box 1956836613, Tehran, Iran}

\author{Amin Farhang}
\affiliation{School of Astronomy, Institute for Research in Fundamental Sciences (IPM), P.O. Box 1956836613, Tehran, Iran}
\affiliation{Iranian National Observatory (INO), Institute for Research in Fundamental Sciences (IPM), P.O. Box 1956836613, Tehran, Iran}

\author{Reza Rezaei}
\affiliation{Department of Physics, Sharif University of Technology, P.O. Box 11365-9161, Tehran, Iran}

\author{Hossein Torkzadeh}
\affiliation{Department of Physics, Isfahan University of Technology, Isfahan 84156-83111, Iran}

\author{Mahdi Abdollahi}
\affiliation{School of Astronomy, Institute for Research in Fundamental Sciences (IPM), P.O. Box 1956836613, Tehran, Iran}

\author{Leila Sadeghi Ardestani}
\affiliation{Iranian National Observatory (INO), Institute for Research in Fundamental Sciences (IPM), P.O. Box 1956836613, Tehran, Iran}

\author{Parisa Hashemi}
\affiliation{Department of Physics, Isfahan University of Technology, Isfahan 84156-83111, Iran}

\author{Saeid Karimi Mianroudi}
\affiliation{Department of Physics, Isfahan University of Technology, Isfahan 84156-83111, Iran}

\author{Mahdiyar Mousavi-Sadr}
\affiliation{School of Astronomy, Institute for Research in Fundamental Sciences (IPM), P.O. Box 1956836613, Tehran, Iran}

\author{Seyed Mohammad Mohajer}
\affiliation{Iranian National Observatory (INO), Institute for Research in Fundamental Sciences (IPM), P.O. Box 1956836613, Tehran, Iran}

\author{Mahdi Saeidifar}
\affiliation{Iranian National Observatory (INO), Institute for Research in Fundamental Sciences (IPM), P.O. Box 1956836613, Tehran, Iran}

\author{Hossein Alirezaei}
\affiliation{Iranian National Observatory (INO), Institute for Research in Fundamental Sciences (IPM), P.O. Box 1956836613, Tehran, Iran}

\author{Rasoul Mirzaei}
\affiliation{Iranian National Observatory (INO), Institute for Research in Fundamental Sciences (IPM), P.O. Box 1956836613, Tehran, Iran}

\author{Sepideh Ghaziasghar}
\affiliation{School of Astronomy, Institute for Research in Fundamental Sciences (IPM), P.O. Box 1956836613, Tehran, Iran}

\author{Hedieh Abdollahi}
\affiliation{School of Astronomy, Institute for Research in Fundamental Sciences (IPM), P.O. Box 1956836613, Tehran, Iran}

\author{Asghar Jafarzadeh}
\affiliation{Iranian National Observatory (INO), Institute for Research in Fundamental Sciences (IPM), P.O. Box 1956836613, Tehran, Iran}

\author{Armin Gholami}
\affiliation{Iranian National Observatory (INO), Institute for Research in Fundamental Sciences (IPM), P.O. Box 1956836613, Tehran, Iran}

\author{Arash Danesh}
\affiliation{Iranian National Observatory (INO), Institute for Research in Fundamental Sciences (IPM), P.O. Box 1956836613, Tehran, Iran}

\author{Amirnezam Amiri}
\affiliation{School of Astronomy, Institute for Research in Fundamental Sciences (IPM), P.O. Box 1956836613, Tehran, Iran}
\affiliation{Iranian National Observatory (INO), Institute for Research in Fundamental Sciences (IPM), P.O. Box 1956836613, Tehran, Iran}

\author{Fatemeh Nikzat}
\affiliation{School of Astronomy, Institute for Research in Fundamental Sciences (IPM), P.O. Box 1956836613, Tehran, Iran}

\begin{abstract}

We present results from the commissioning of INO340, a 3.4\,m Ritchey--Chr\'etien Cassegrain telescope of the Iranian National Observatory (INO), located at 3600\,m on Mount Gargash. Following first light in September 2022, we report the results of the commissioning campaign and its first pilot science programs. Pointing and tracking tests show sub-arcsecond blind pointing and
steady-state tracking errors, consistent with design requirements under representative wind loading.  Image quality measured over three months reaches 0.8--1.0\,arcsec FWHM and closely follows the atmospheric seeing, indicating that the telescope optics do not limit image quality. The active optics system, correcting 15 Zernike modes on primary mirror (M1) and five degrees of freedom on secondary mirror (M2), operates within specification, with early residual aberrations substantially reduced. We demonstrate the telescope's scientific capabilities through three programs. Time-resolved photometry of the redback millisecond pulsar PSR\,J2215+5135 yields a neutron star mass consistent with previous WHT/GTC measurements while extending the orbital phase coverage. Deep imaging of the Local Group starburst dwarf IC\,10 reaches 80\% photometric completeness at $g \sim 23.2$, $r \sim 22.2$, and $i \sim 22.0$~mag. Optical follow-up of GRB\,251013C from 3 hours to 23 days after the trigger provides measurements at later epochs consistent with the re-brightening reported by other facilities. Together these results establish INO340 as a fully functional, scientifically productive facility, well matched to its design goals and poised to fill a significant longitudinal gap in the global network of time-domain and general-purpose optical observatories.

\end{abstract}



\section{Introduction} \label{sec:sec1}

The construction and commissioning of a new national observatory represents a significant milestone in the development of a country's scientific infrastructure. The Iranian National Observatory, located on the summit of Mount Gargash in central Iran (longitude $51^\circ19.080'$\,E, latitude $33^\circ40.413'$\,N) at an altitude of 3600\,m, has been developed as Iran's flagship facility for observational astronomy \citep{Khosroshahi22}. The observatory is centred on the INO340 telescope, a 3.4\,m aperture optical telescope employing a Ritchey--Chr\'etien Cassegrain design, and represents the first large-aperture, research-class telescope to be designed, constructed, and commissioned within the country.

The site-selection campaign, initiated in 2001 and completed in 2006, evaluated more than 40 candidate locations using differential image motion monitor (DIMM) measurements \citep{Nasiri19}. Mount Gargash was subsequently selected following a monitoring campaign conducted between 2008 and 2012, which established a median seeing of approximately 0.7 arcsec FWHM and more than 250 clear nights per year. Further microthermal measurements and computational fluid dynamics (CFD) simulations were used to characterize atmospheric conditions and optimize the positioning and elevation of the observatory enclosure \citep{Khosroshahi11,Danesh19,Mohajer22}.

The INO conceptual design was initiated in 2008, with optical design completed and the primary mirror ordered in the early stages of the project \citep{Korhonen16, Nasiri19}. Civil construction on the summit began in 2017, following a final design review and acceptance. The telescope mount was installed at the site in 2021, and the mirror coating system was completed in 2022, thus enabling astronomical first light in September 2022. A detailed account of the development of the project, including the telescope and enclosure manufacturing and the site infrastructure, is presented in \citet{Khosroshahi22}.

The INO340 telescope employs an altitude-azimuth (Alt-Az) mount and a Ritchey--Chrétien optical configuration with a 3.4\,m monolithic primary mirror (M1) and a secondary mirror (M2). Both mirrors are fabricated from Zerodur, while the optical alignment and correction of low-order aberrations are provided by the active optics system. The observatory currently operates INOCAM1, an imaging instrument equipped with a $4096 \times 4096$ pixel detector, providing a field of view of $3.3' \times 3.3'$ at the Cassegrain focus, extendable to $6.6' \times 6.6'$ with a focal reducer.

Commissioning a new telescope involves a systematic characterization of all mechanical, optical, control and electrical subsystems under realistic conditions, followed by a demonstration of scientific capability through reference missions. For INO340, commissioning activities have focused on four principal areas: (i) verification of the telescope mechanics, including pointing, tracking, and active optics performance; (ii) characterisation of the delivered image quality under operational conditions and comparison with the atmospheric seeing at the site; (iii) development and validation of the data reduction pipeline; and (iv) pilot science observations spanning the primary research themes of the observatory.

\begin{figure*}[t]
\centering
\includegraphics[width=0.95\textwidth]{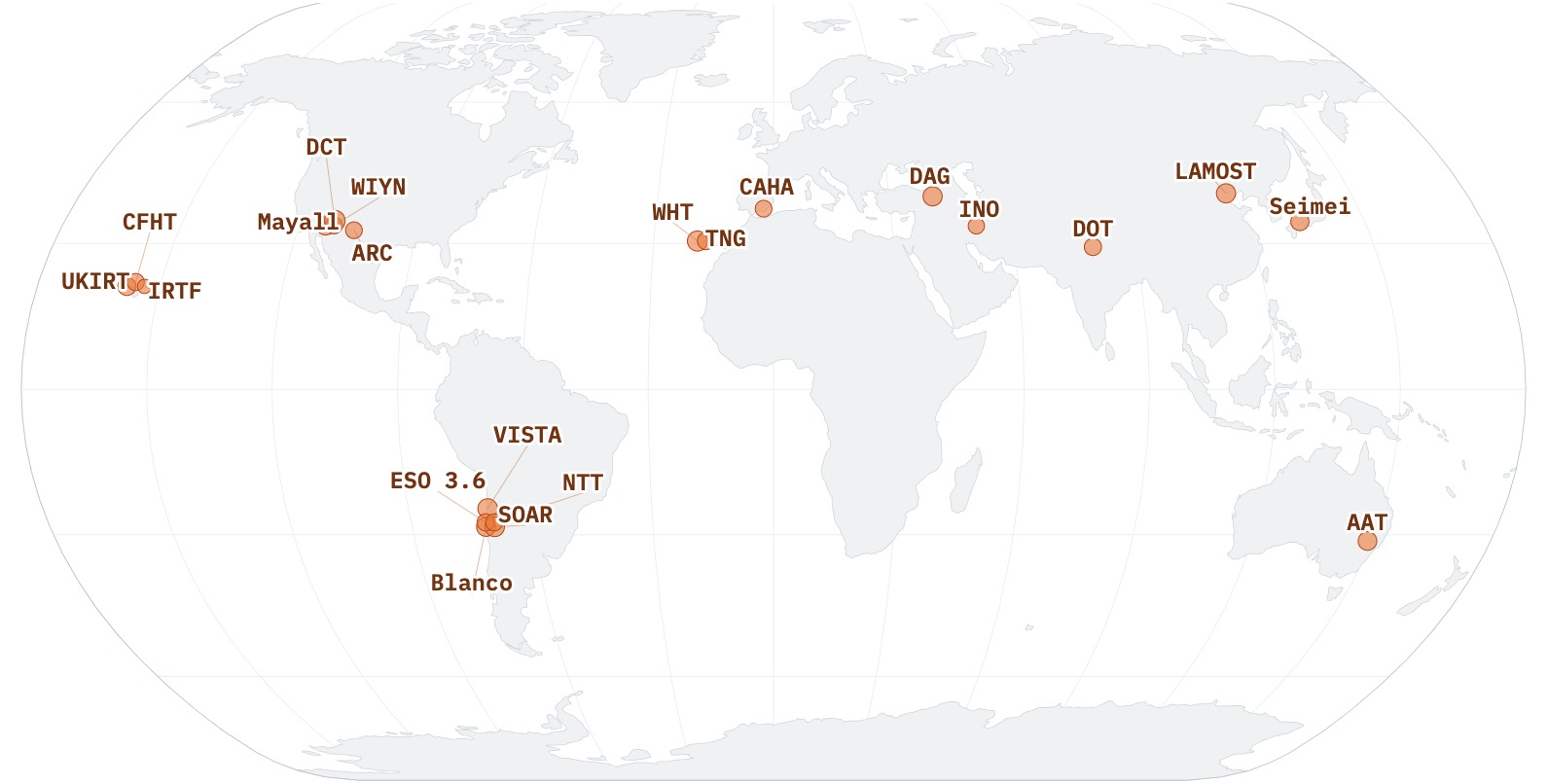}
	\caption{Global map of the 3-4m aperture telescopes commissioned between 1970 and 2025. The Iranian National Observatory (INO) along with The Eastern Anatolia Observatory (or DAG)  and The Devasthal Optical Telescope (DOT), are commissioning over the past decade.}
	\label{fig:fig_3-4meter}
\end{figure*}

The scientific exploitation of INO is organised around four major research areas: studies of the Solar System and exoplanet detection; the interstellar medium, star formation, and stellar evolution; galaxy formation and evolution, including the roles of dark matter and dark energy; and time-domain and transient astrophysics. The commissioning observations presented in this paper were selected to sample each of these themes, demonstrating the telescope's capability across a range of astrophysical applications. These include high-precision time-resolved photometry of the millisecond pulsar system PSR\,J2215+5135 \citep{Linares2018}, resolved stellar population studies in the Local Group starburst dwarf galaxy IC\,10, and optical afterglow monitoring of the long-duration gamma-ray burst GRB\,251013C.

INO340 covers an important and currently under-served geographic position in the global network of medium-class optical telescopes. Located between the major telescope concentrations in Europe and East Asia, the observatory provides longitudinal coverage that is particularly valuable for time-domain astronomy, enabling continuous monitoring of transient events and reducing gaps in global observing campaigns. Fig.~\ref{fig:fig_3-4meter} presents the global map of the 3 to 4\,m aperture telescopes around the globe commissioning since 1970. The Iranian National Observatory (INO) along with The Eastern Anatolia Observatory (or DAG)  and The Devasthal Optical Telescope (DOT), has become operational over the past decade, a remarkable simultaneous but not coordinated effort by Iran, Turkiye and India. The INO340's combination of aperture, site quality, and geographic location positions it as a significant contributor to both national and international observational programs in the coming decade.

This paper is organized as follows. Section~\ref{sec:sec2} describes the mechanical design and performance of the INO340 telescope. Section~\ref{sec:sec3} summarizes the main design characteristics and operational features of the observatory enclosure. Section~\ref{sec:sec4} describes the mirror coating system. Sections~\ref{sec:sec5} and~\ref{sec:sec6} cover the optical design and the telescope control system, respectively. Section~\ref{sec:sec7} describes the imaging instrument INOCAM1. The point spread function measurements from commissioning observations are reported in Section~\ref{sec:sec8}, followed by a detailed error analysis in Section~\ref{sec:sec9}. Section~\ref{sec:sec10} presents the early science results from the commissioning programme, and Section~\ref{sec:sec11} summarises the conclusions.

\section{INO340 Telescope Mount} 
\label{sec:sec2}
\begin{figure*}[t]
\centering
\includegraphics[width=0.95\textwidth]{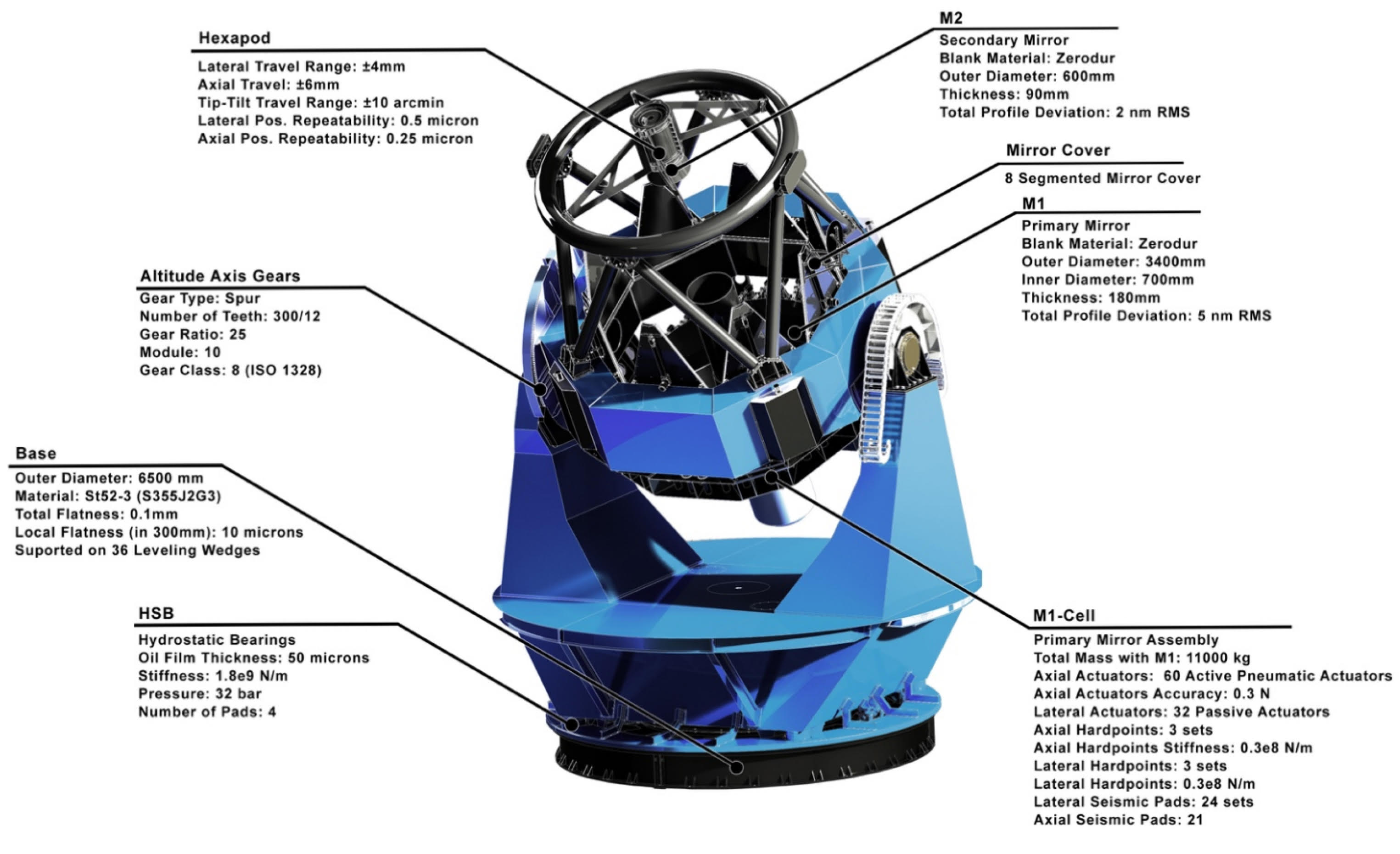}
	\caption{Annotated diagram of the INO340 telescope structure, highlighting the key mechanical and optical subsystems. The diagram shows the M1 and M2 Zerodur mirrors, the segmented mirror cover, the hexapod-based active collimation system for M2, the spur-gear-based altitude axis drive, and the hydrostatic bearing system. Structural parameters of the base, mirror cell, and support systems are also indicated, including actuator configurations, gear ratios, and stiffness values.}
	\label{fig:fig_telescope}
\end{figure*}

The Iranian National Observatory telescope is an Alt-Az optical telescope. It is equipped with a 3.4 m monolithic meniscus primary mirror and follows a Ritchey--Chr\'etien Cassegrain optical design (Fig.~\ref{fig:fig_telescope}). The telescope has a focal ratio of f/11.25.

The telescope structure, mounted on an altitude-azimuth platform, has a total mass of about 90 tonnes and a height of 11 m. It was designed to meet strict performance requirements, including a tracking precision of 0.2 arcsec over a 10-minute interval and a blind pointing accuracy of 3 arcsec in the presence of up to 8\,m/s wind speed. The wind speed distribution analysis indicated that the specified performance requirements are satisfied with a statistical probability of 75\% under the prevailing wind conditions.

The telescope is supported by a rigid pier measuring 10\,m in height and 6.5\,m in diameter, with walls 1 m thick. Of this height, 3\,m extend below ground level.  The pier is circumferentially isolated from the surrounding bedrock to minimize the transmission of vibrations. Simulations show that, under the full telescope load, the pier has a first natural frequency of 15.8 Hz.

The altitude, azimuth, and rotator axes of the telescope can accelerate up to $1~\mathrm{deg\,s^{-2}}$ and reach a maximum velocity of $3~\mathrm{deg\,s^{-1}}$. Each axis is driven by a pair of torque motors and spur gears configured to suppress gear backlash. Spur gears minimize sliding between gear flanks, reducing stick-slip and friction and ensuring smooth, precise motion. 

The primary mirror has an outer diameter of 3400 mm with a central hole of 700 mm. It is supported axially by 60 pneumatic actuators and laterally by 32 passive counterweight-type actuators. The secondary mirror has an outer diameter of 602 mm. Both mirrors are made of Zerodur, a material with an exceptionally low coefficient of thermal expansion. The active axial support system of the primary mirror corrects its shape in the lowest nine mechanical modes, with a control bandwidth of 0.01 Hz. The secondary mirror is mounted on an active collimation system (ACS), implemented as a hexapod mechanism, which also operates at a 0.01 Hz control bandwidth and achieves full-range motion within 60 s.

The telescope employs a monolithic primary mirror and a hexapod-mounted secondary mirror, whose optical and mechanical characteristics and active control systems are described in Sections~\ref{sec:sec5} and~\ref{sec:active_optic}, respectively.

The tracking specifications distinguish between mount tracking performance without guide-star corrections and closed-loop autoguiding performance. In the former configuration, tracking is maintained using the telescope control system and its encoder feedback, whereas in the latter, additional corrections are applied using continuous measurements of a reference star from the off-axis autoguider. These two measurements therefore characterize different levels of tracking performance and are reported separately in Table~\ref{tab:performance}.

\begin{table*}[ht]
\centering
\caption{Design specifications and currently achieved performance of the INO340 telescope, the INOCAM1 imaging instrument, and the dome.}

\begin{tabular}{|l|l|c|c|}
\hline
\textbf{Subsystem} & \parbox[t]{6cm}{\textbf{Measurement}} & \textbf{Achieved} & \textbf{Target} \\
\hline
\multirow{9}{*}{Telescope} 
 & \parbox[t]{6cm}{Pointing accuracy (pointing model)} & 1 arcsec (RMS) & < 3 arcsec (RMS) \\
\cline{2-4}
 & \parbox[t]{6cm}{Open-loop tracking accuracy (10 min)} & 1-2 arcsec (RMS) & < 5 arcsec (RMS)* \\
\cline{2-4}
 & \parbox[t]{6cm}{Closed-loop tracking accuracy with auto-guider (10 min)}
& 0.3 arcsec (RMS) & < 0.2 arcsec (RMS) \\ 
\cline{2-4}
 & \parbox[t]{6cm}{Field de-rotator} & $\pm 270$ deg & $\pm 270$ deg \\
\cline{2-4}
 & \parbox[t]{6cm}{Angle from Zenith (max)} & 75 deg & 75 deg \\
\cline{2-4}
 & \parbox[t]{6cm}{Azimuth slewing speed (max)} & $3~\mathrm{deg\,s^{-1}}$ & $3~\mathrm{deg\,s^{-1}}$ \\
\cline{2-4}
 & \parbox[t]{6cm}{Altitude slewing speed (max)} & $3~\mathrm{deg\,s^{-1}}$ & $3~\mathrm{deg\,s^{-1}}$ \\
\cline{2-4}
 & \parbox[t]{6cm}{Seeing (all effects combined) - mean} & 0.80 arcsec & 0.80 arcsec (0.65 arcsec** + 0.15 arcsec***) \\
\cline{2-4}
 & \parbox[t]{6cm}{Seeing (all effects combined)\newline 1st quartile} & 0.60 arcsec & 0.65 arcsec (0.5 arcsec** + 0.15 arcsec***) \\
\hline
\multirow{6}{*}{INOCAM1} & \parbox[t]{6cm}{Astrometric accuracy\newline (full field - no field flattener)} & 0.7 arcsec (4 arcmin) & 0.5 arcsec \\
\cline{2-4}
 & \parbox[t]{6cm}{Astrometric accuracy\newline (full field - with field flattener)} & 0.3 arcsec (10 arcmin) & 0.5 arcsec (20 arcmin) \\
\cline{2-4}
 & \parbox[t]{6cm}{Limiting magnitude (1 sec, r)} & 18.5 mag & -- \\
\cline{2-4}
 & \parbox[t]{6cm}{Limiting magnitude (1 min, r)\newline $5\sigma$ detection} & 21.5 mag & -- \\
\cline{2-4}
 & \parbox[t]{6cm}{Lowest temperature achieved} & -10 deg C (device limit) & -170 deg C \\
\cline{2-4}
 & \parbox[t]{6cm}{Filters} & ugri, UBVRI, and H$\alpha$ & ugri, UBVRI, and H$\alpha$ \\
\hline
\multirow{4}{*}{Dome} & \parbox[t]{6cm}{Rotation limit} & No limit & No limit \\
\cline{2-4}
 & \parbox[t]{6cm}{Rotation Speed} & $0.8~\mathrm{deg\,s^{-1}}$ & $3~\mathrm{deg\,s^{-1}}$ \\
\cline{2-4}
 & \parbox[t]{6cm}{Rotation Acceleration} & $0.5~\mathrm{deg\,s^{-2}}$ & $1~\mathrm{deg\,s^{-2}}$ \\
\cline{2-4}
& \parbox[t]{6cm}{Dome azimuth synchronization with telescope} & Discrete positioning & Discrete positioning \\
\hline
\multicolumn{4}{|c|}{\parbox{0.9\linewidth}{\footnotesize
* The 5\,arcsec value represents the upper design limit specified during the initial system design\\
** Atmospheric seeing only \\
*** Seeing from all other contributors (telescope optics, mirror seeing, dome, and camera)
}}\\
\hline
\end{tabular}
\label{tab:performance}
\end{table*}

The astrometric accuracy values, listed in Table~\ref{tab:performance}, characterize the positional accuracy across the specified imaging field after astrometric calibration. They should be distinguished from the centroiding precision of individual stellar images. Although stellar centroids can be measured to a fraction of a pixel, the final astrometric accuracy also depends on the reference catalog, the quality of the WCS solution, residual optical distortions, and other systematic effects. Thus, sub-pixel centroiding precision does not necessarily translate into equivalent full-field astrometric accuracy.

\section{INO340 Enclosure Design and Construction}
 \label{sec:sec3}

\begin{figure*}[t]
\centering
\includegraphics[width=0.80\textwidth]{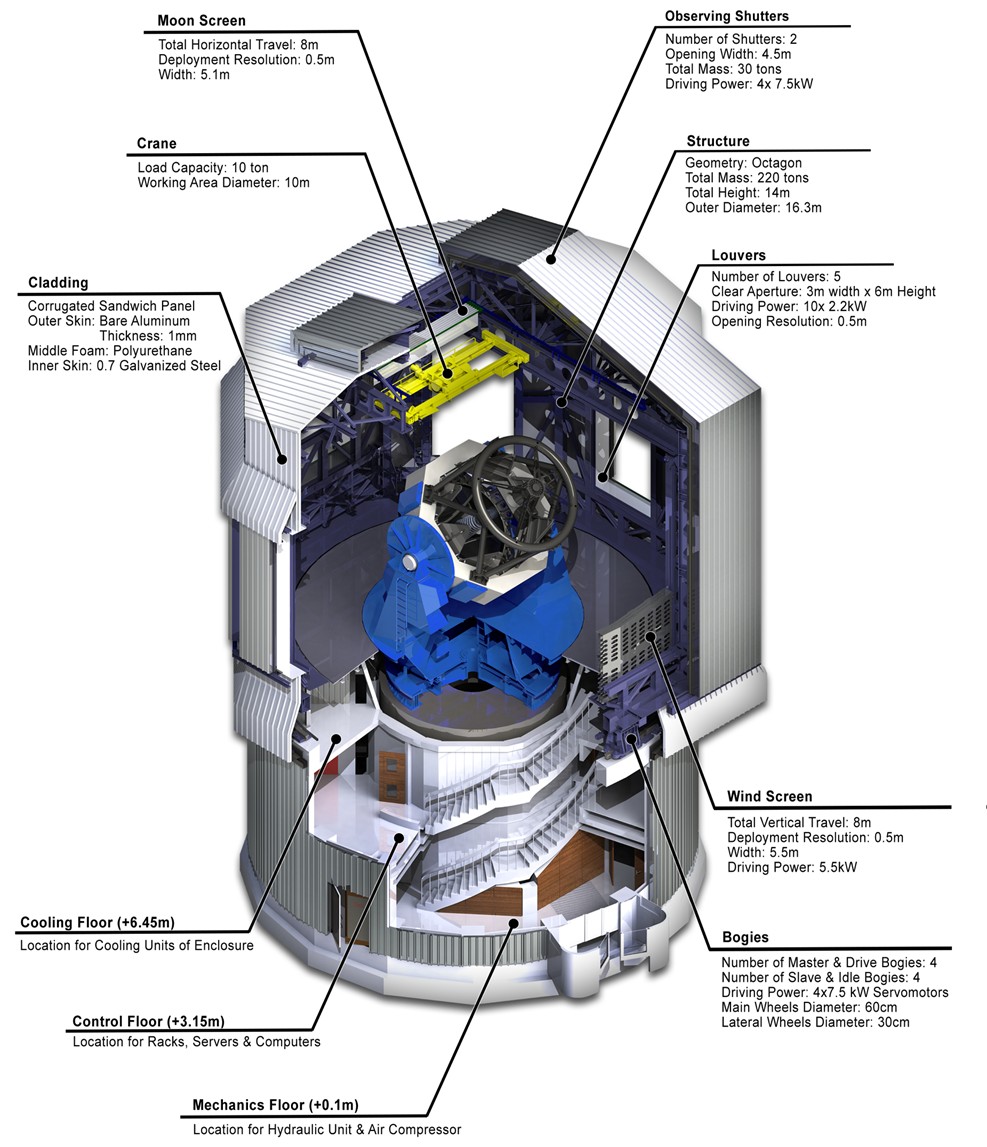}
	\caption{Annotated cutaway view of the INO340 enclosure, showing the main structural and operational components, including the rotating dome, observing shutters, ventilation louvers, wind and moon screens, ceiling crane, and supporting bogies. The three internal levels are also indicated: the mechanics floor (+0.1 m), observing floor (+3.15 m), and cooling floor (+6.45 m).}
	\label{fig:fig_dome}
\end{figure*}

The INO340 enclosure was designed to provide a stable observing environment while minimizing the effects of wind, thermal turbulence, and dust on telescope performance. Its overall dimensions and architectural configuration were determined using the site characterization results, particularly microthermal measurements, which indicated that positioning the primary mirror approximately 12.5\,m above the surrounding ground level would reduce the contribution of near-ground turbulence \citep{Khosroshahi11,Nasiri19}. The enclosure comprises a fixed concrete building and a rotating octagonal dome with a total mass of 220 tonnes, supported by eight bogies on a circular rail (Fig.~\ref{fig:fig_dome}). A comprehensive description of the enclosure design, manufacturing, and construction is provided by \citet{Mohajer22}.

The dome provides a 4.4\,m clear observing aperture, with two motorized shutters that can be fully opened or closed in approximately 50\,s. Five adjustable ventilation louvers facilitate air exchange and help remove accumulated warm air from the enclosure, thereby reducing dome-induced thermal turbulence. Additional wind and moon screens are installed to reduce wind buffeting on the telescope and limit stray moonlight, respectively. The enclosure also incorporates an Enclosure Control System (ECS), integrated with the Telescope Control System (TCS), which coordinates dome rotation with telescope azimuth and controls the shutters, ventilation louvers, and other enclosure subsystems. Dedicated interlock and safety systems ensure coordinated operation of the enclosure and telescope.

\section{INO340 Coating System} \label{sec:sec4}
\label{Coating}

The coating system of the INO340 is designed and constructed for the periodic recoating of telescope mirrors. It comprises a vacuum chamber, a set of vacuum pumps, a sputtering unit, and sensors for monitoring pressure, temperature, and coating thickness.

The main chamber is made of stainless steel, with an internal diameter of 4 m and a height of 3 m. The upper section of the chamber, weighing approximately 4 tonnes, can be raised or lowered using four synchronized hydraulic jacks. The lower section moves along rails driven by servo motors, enabling efficient mirror handling. The mirrors are supported on a whiffle tree system to ensure uniform distribution of mechanical forces during coating. The mirror and whiffle tree shaft are rotated by a servo motor coupled through a timing belt, with position feedback provided by a high-precision encoder.

The vacuum system includes a screw pump, a Roots pump, and three turbomolecular pumps, which together achieve a base pressure of $10^{-7}$ mbar. A cold plate cooled by liquid nitrogen is also installed to trap residual particles and contaminants at low pressures.

The sputtering subsystem uses a high-purity aluminum (5N) target to deposit a reflective coating with a thickness of approximately 90 nm on the mirror surface. The coating uniformity was assessed using witness samples placed at different radial positions on the same position of the mirror, yielding a radial thickness variation of  $90 \pm 2$ nm. The azimuthal uniformity was not directly measured, but is expected to be at least as good as the radial value due to the continuous rotation of the mirror during deposition. The reflectivity of the coated mirror was not measured directly, but a representative witness sample yielded a reflectivity of approximately 90\%, consistent with the typical performance of freshly deposited aluminum.

The M1 mirror was coated in July 2022. Under normal operating conditions, the coating is expected to remain effective for approximately four years, with recoating planned as needed based on its performance to maintain the required reflectivity and image quality.

\section{INO340 telescope optics} \label{sec:sec5}
\subsection{INO340 optical specifications and design parameters}

The INO340 telescope adopts a classical Ritchey‐Chrétien (RC) two‐mirror optical design \citep{Shomali22}. A Ritchey--Chr\'etien telescope is a specialized form of the Cassegrain design, in which both the primary and secondary mirrors are hyperbolic. This configuration effectively eliminates off-axis aberrations such as coma, thereby providing high-quality imaging across a wide field of view \citep{Ritchey28, coma10}.

The key optical design parameters and the detailed specifications of the INO340 mirrors are listed in Table~\ref{tab:optical_mirror_specs}.

\subsection{Mechanical Characteristics of INO340 mirrors}

Both mirrors are fabricated from Zerodur grade 10162e, a low-expansion glass-ceramic material with a coefficient of thermal expansion (CTE) of $0.042 \times 10^{-6}~\mathrm{K}^{-1}$. Both optical surfaces are coated with unprotected aluminum, providing high reflectivity across the designed wavelength range of 325--2500 nm.

The primary mirror is a monolithic meniscus with an aspect ratio of 18.9, designed to provide an appropriate balance between structural stiffness and weight. The secondary mirror is convex with an aspect ratio of 6.7, and forms part of the Ritchey--Chrétien optical configuration. Their principal geometrical and mechanical specifications are summarized in Table~\ref{tab:optical_mirror_specs}.

The secondary mirror is convex and supported passively, but it is mounted on a high-precision hexapod actuator system. This allows computer-controlled adjustment in five degrees of freedom (excluding rotation about the optical axis), enabling fine alignment of the telescope’s optical path. Such adjustability is crucial for maintaining collimation and compensating for flexure or thermal shifts in the structure. Table~\ref{tab:optical_mirror_specs} summarizes the key mechanical properties of the INO340 primary and secondary mirrors.

\begin{table*}[t]
\centering
\caption{Optical, geometrical, and mechanical specifications of the INO340 telescope.}
\label{tab:optical_mirror_specs}
\small
\setlength{\tabcolsep}{5pt}
\renewcommand{\arraystretch}{1.25}

\begin{tabular}{|l|l|}
\hline
\multicolumn{2}{|c|}{\textbf{Telescope optical parameters}} \\
\hline

\parbox[t]{0.30\textwidth}{Optical configuration} &
\parbox[t]{0.65\textwidth}{Ritchey--Chr\'etien Cassegrain} \\
\hline

\parbox[t]{0.30\textwidth}{Wavelength range} &
\parbox[t]{0.65\textwidth}{325--2500 nm} \\
\hline

\parbox[t]{0.30\textwidth}{Primary mirror diameter (OD/ID, nominal)} &
\parbox[t]{0.65\textwidth}{3400 / 700 mm} \\
\hline

\parbox[t]{0.30\textwidth}{Primary mirror focal ratio} &
\parbox[t]{0.65\textwidth}{f/1.48} \\
\hline

\parbox[t]{0.30\textwidth}{Exit focal ratio} &
\parbox[t]{0.65\textwidth}{f/11.25} \\
\hline

\parbox[t]{0.30\textwidth}{Entrance pupil location} &
\parbox[t]{0.65\textwidth}{On the primary mirror} \\
\hline

\parbox[t]{0.30\textwidth}{Back focal distance} &
\parbox[t]{0.65\textwidth}{1670 mm} \\
\hline

\parbox[t]{0.30\textwidth}{Unvignetted field of view diameter} &
\parbox[t]{0.65\textwidth}{$20^{\prime}$} \\
\hline

\parbox[t]{0.30\textwidth}{Scale at Cassegrain focus} &
\parbox[t]{0.65\textwidth}{0.185 mm/arcsec (5.398 arcsec/mm)} \\
\hline

\multicolumn{2}{|c|}{\textbf{Optical prescription}} \\
\hline

\parbox[t]{0.30\textwidth}{Primary mirror (M1)} &
\parbox[t]{0.65\textwidth}{Radius of curvature: $-10120.0$ mm;
diameter: 3400 mm; asphericity: $-1.0064$} \\
\hline

\parbox[t]{0.30\textwidth}{Secondary mirror (M2)} &
\parbox[t]{0.65\textwidth}{Radius of curvature: $-1814.15$ mm;
diameter: 600 mm; asphericity: $-1.7674$} \\
\hline

\parbox[t]{0.30\textwidth}{Focal plane} &
\parbox[t]{0.65\textwidth}{Radius of curvature: $-823.6$ mm;
diameter: 334 mm; asphericity: 0} \\
\hline

\multicolumn{2}{|c|}{\textbf{Mirror mechanical and material specifications}} \\
\hline

\parbox[t]{0.30\textwidth}{Mirror material (M1 and M2)} &
\parbox[t]{0.65\textwidth}{Zerodur, grade 10162e,
$\mathrm{CTE}=0.042\times10^{-6}\,\mathrm{K}^{-1}$} \\
\hline

\parbox[t]{0.30\textwidth}{Coating (M1 and M2)} &
\parbox[t]{0.65\textwidth}{Unprotected aluminum} \\
\hline

\parbox[t]{0.30\textwidth}{M1 shape and aspect ratio} &
\parbox[t]{0.65\textwidth}{Meniscus; aspect ratio = 18.9} \\
\hline

\parbox[t]{0.30\textwidth}{M2 shape and aspect ratio} &
\parbox[t]{0.65\textwidth}{Convex; aspect ratio = 6.7} \\
\hline

\parbox[t]{0.30\textwidth}{M1 support system} &
\parbox[t]{0.65\textwidth}{Active axial support; correction of
the lowest 15 Zernike modes (piston, tip/tilt, defocus,
astigmatism, coma, trefoil, and spherical aberration);
active optics bandwidth: 0.01 Hz} \\
\hline

\parbox[t]{0.30\textwidth}{M2 support system} &
\parbox[t]{0.65\textwidth}{Passive supports; rigid-body
adjustment in five degrees of freedom by computer control} \\
\hline

\end{tabular}
\end{table*}

\subsection{Image Quality Analysis} \label{subsec:sec6}

There are several ways to evaluate the image quality of a telescope. One of the most common is by using the spot radius. A spot diagram shows where light rays intersect on the image plane, and the root-mean-square (RMS) spot radius gives a numerical measure of the optical quality. By comparing the spot radius produced by optical aberrations with that induced by atmospheric turbulence, the effectiveness of the optical design can be assessed.

\begin{figure*}[t]
\centering
\includegraphics[width=\textwidth]{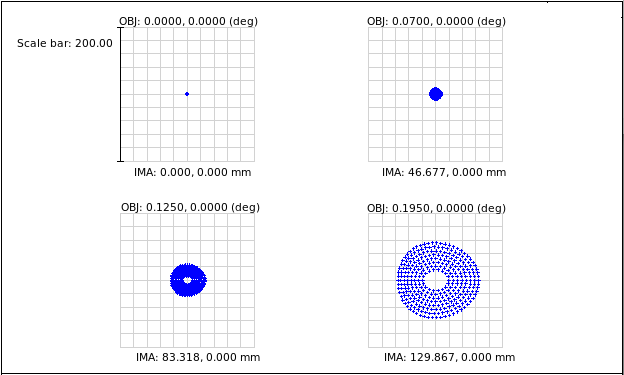}
\caption{Spot diagrams of the INO340 optical system at four field positions on the best-fit curved focal surface. The field angles and corresponding image heights are indicated in each panel. The scale bar represents $200\,\mu$m, equivalent to approximately $1.08$ arcsec at the Cassegrain focus.}
	\label{fig:fig_spot1}
\end{figure*}

To illustrate this, spot diagrams for different field positions were calculated. Figure~\ref{fig:fig_spot1} presents the results on the best (curved) focal surface for four off-axis field positions. The field angles and corresponding image heights are indicated in each panel. The scale bar represents $200\,\mu$m in the focal plane, equivalent to approximately $1.08$ arcsec at the Cassegrain focus, for a plate scale of $5.398$ arcsec mm$^{-1}$. Assuming a typical atmospheric seeing of $\rho_a = 0.5$ arcsec ($92.6\,\mu$m at the focal plane), the RMS spot radius due to intrinsic optical aberrations remains below this value across the entire field of view.

\begin{figure*}[t]
\centering
\includegraphics[width=\textwidth]{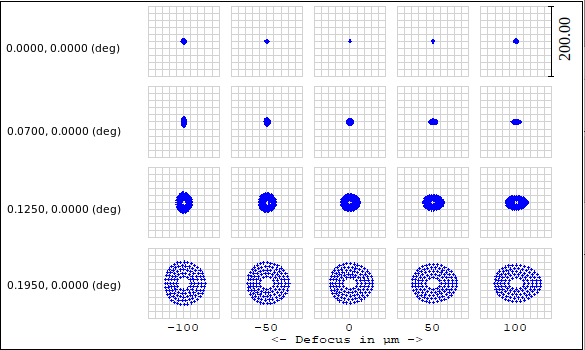}
	\caption{Through-focus spot diagrams at four field positions, illustrating the effect of axial displacement of the focal plane on image quality. The elongation of the spots highlights the effect of astigmatism. The scale bar represents $200\,\mu$m, equivalent to approximately $1.08$ arcsec at the Cassegrain focus.}
	\label{fig:fig_spot2}
\end{figure*}

 Figure~\ref{fig:fig_spot2} further illustrates the sensitivity of the optical system to defocus. The RMS spot radius remains below $0.5$ arcsec for axial displacements of the focal plane within $\pm 0.1$ mm, demonstrating the robustness of the optical design to modest defocusing.

\subsection{Active optics system}
\label{sec:active_optic}

\begin{figure*}
\centering
\begin{minipage}{0.49\linewidth}
\centering
\includegraphics[width=\linewidth]{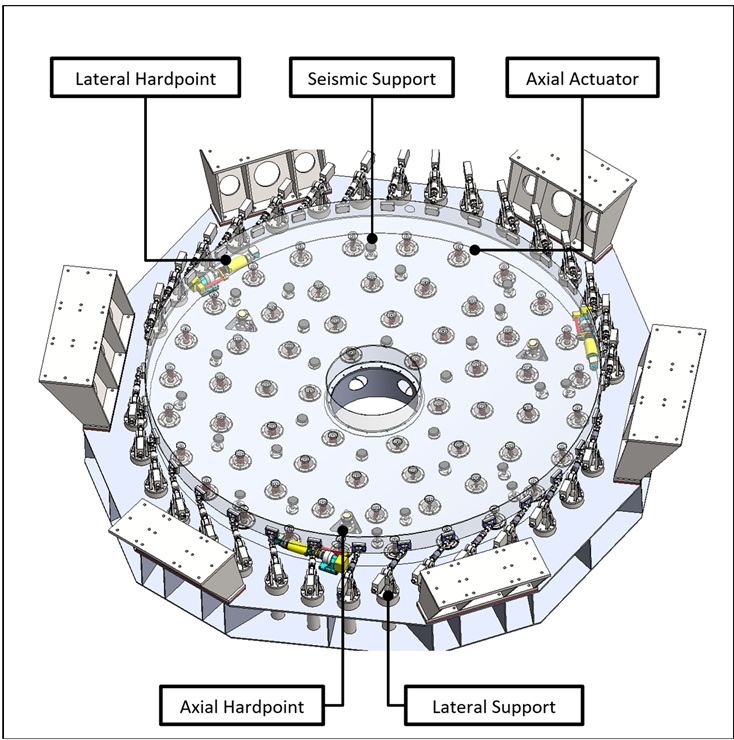}\\
(a) Mirror cell
\end{minipage}
\hfill
\begin{minipage}{0.49\linewidth}
\centering
\includegraphics[width=\linewidth]{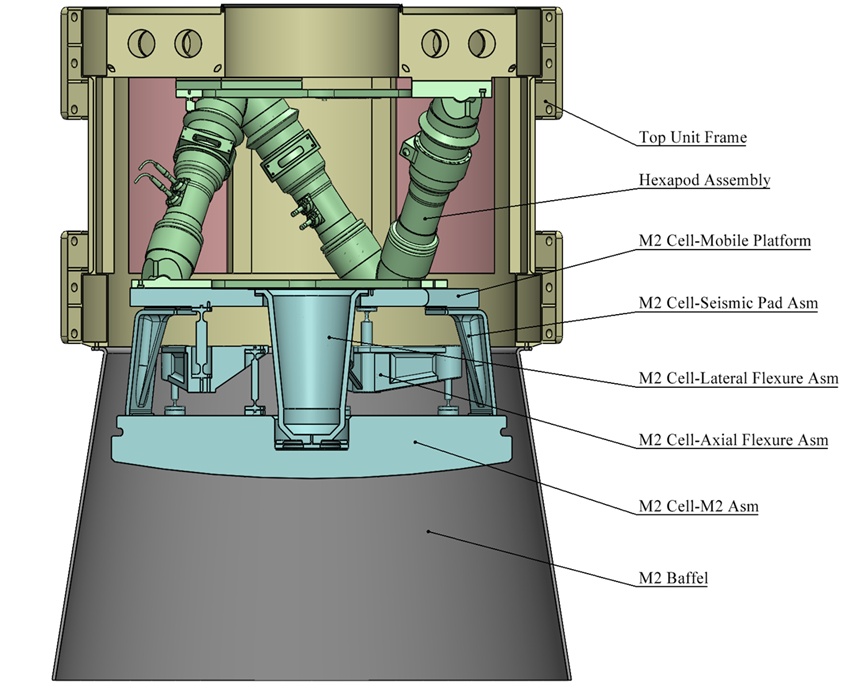}\\
(b) Hexapod system
\end{minipage}
\caption{The INO340 active optics system: (a) mirror cell maintaining M1 in optimal position and shape; (b) hexapod providing rigid-body adjustment of M2.}
\label{fig:M1_M2_AOS}
\end{figure*}

The Active Optics System (AOS) maintains the optical performance of INO340 by controlling the shape of the primary mirror and the position of the secondary mirror. M1 is supported by 60 active pneumatic axial actuators and 32 passive lateral counterweight-type actuators, while M2 is mounted on a precision hexapod that provides computer-controlled adjustment in five degrees of freedom. The arrangement of the lateral supports is optimized to minimize mirror deformation (Fig.~\ref{fig:M1_M2_AOS}).

The AOS operates in either open-loop mode, using pre-calibrated lookup tables, or closed-loop mode, using feedback from a Shack--Hartmann wavefront sensor (SHWFS). Its control architecture comprises three levels: individual actuator-force regulation, an inner loop maintaining the equilibrium of M1 within a 1\,Hz bandwidth, and an outer loop correcting optical aberrations with a bandwidth of 0.01\,Hz.

The Shack-Hartmann wavefront sensor provides feedback to the mirror cell and M2 hexapod for correcting low-order optical aberrations. Tilt, defocus, and coma are compensated through adjustments of M2, whereas astigmatism and trefoil are corrected by deforming M1. The AOS is designed to correct the lowest 15 Zernike modes, while higher-order aberrations remain outside its correction capability.

The mirror cell is designed to minimize localized surface deformations arising from actuator forces. These effects were accounted for during mirror polishing, while the lateral support configuration was optimized and evaluated using finite-element analysis to assess M1 deformation under different loading conditions.

\subsection{INO Shack--Hartmann Wavefront Sensor}

The Shack-Hartmann wavefront sensor (SHWFS) monitors image quality and provides feedback in the form of Zernike coefficients for the outer-loop control of the AOS. In the INO340 correction scheme, aberrations such as coma and tilt are compensated by adjusting M2, while focus is controlled by moving the camera. Other low-order aberrations, such as astigmatism and trefoil, are corrected by controlled deformation of M1.

The outer-loop control generates a new set of force commands for the axial actuators of M1, every 100~s. To prevent interference with the inner-loop control, these force values are calculated such that the overall equilibrium conditions of the mirror are preserved.  The commanded force for each actuator is the sum of contributions from the inner- and outer-loop controls, with a proportional controller ensuring that the desired actuator forces are reached accurately. The SHWFS used in the INO340 AOS follows the standard Shack--Hartmann configuration.

The sensor consists of a lenslet array located at a plane conjugate to the telescope entrance pupil. Under a flat wavefront, each lenslet forms a focused spot at its focal plane. When the incoming wavefront is distorted, the spots are displaced proportionally to the local wavefront tilt. By measuring these displacements, the wavefront slope over each sub-aperture is determined, and a complete slope map of the pupil is reconstructed.  

The INO SHWFS uses a $46.7$~mm focal length lenslet array arranged in a $7 \times 7$ square grid, with a lenslet pitch of $500~\mu$m and spherical lens profiles. A $40$~mm focal length collimator lens is paired with the array. The wavefront slopes are sampled at 36 effective sub-apertures, each corresponding to an area of approximately $48.5 \times 48.5$~cm on the telescope pupil.  

The detector is a Teledyne e2v 47-10 CCD camera (Aluma 47-10), whose specifications are listed in Table~\ref{tab:shwfs_camera_spec}. Both the SHWFS and the auto-guiding system share light from the same guide star. A probe system equipped with a movable pick-off mirror can select targets anywhere within the technical field. Light is then directed to a beam splitter, which sends it into two orthogonal channels: one for the SHWFS and the other for the auto-guider.

\begin{table}[t]
\centering
\caption{Manufacturer specifications of the Teledyne e2v CCD47-10 sensor installed in the SBIG Aluma 47-10 camera used in the Shack--Hartmann wavefront sensor.}
\label{tab:shwfs_camera_spec}
\small
\begin{tabular}{lc}
\hline
\hline
\textbf{Parameter} & \textbf{Specification} \\
\hline
Detector type & Back-illuminated CCD \\
Detector model & Teledyne e2v CCD47-10 \\
Nominal active pixel array & $1024 \times 1024$ pixels \\
Sensor dimensions & $13.3 \times 13.3$ mm \\
Pixel size & $13 \times 13\,\mu$m \\
Active Area & $10.0 \times 10.0$ mm \\
Peak quantum efficiency & $93\%$ \\
Read noise & $5\,e^-$ (typical) \\
Dark current & $<0.2\,e^-\,\mathrm{pixel}^{-1}\,\mathrm{s}^{-1}$ \\
\hline
\hline
\end{tabular}
\tablecomments{All values are manufacturer specifications and are not independent measurements obtained during telescope commissioning.}
\end{table}

\section{INO340 Control System} \label{sec:sec6}

\subsection{Architecture}

The INO340 Control System (INOCS) governs the INO340 telescope and its observing facilities \citep{Ravanmehr14}. Its primary function is to coordinate the observatory’s mechanical, optical, and electronic subsystems to deliver light from astronomical objects to the science instruments. It also ensures stable operation and robustness against external disturbances \citep{Jafarzadeh14}.

INOCS is organized into several interconnected subsystems: \textbf{OMS}, \textbf{OSS},  \textbf{TCSS}, \textbf{ECS}, \textbf{ACS}, \textbf{ICS}, \textbf{ILS}, and \textbf{BMS} \citep{Ravanmehr16}. Each subsystem integrates hardware, electronics, software, computing units, and networking infrastructure to perform its dedicated functions.  

\begin{itemize}
    \item \textbf{OMS (Observatory Monitoring System)} is responsible for high-level monitoring of the observatory. It incorporates a logging and archiving facility that collects engineering, operational, and performance data, together with user interfaces for data access. The central database infrastructure of INOCS resides within this subsystem.

  \item \textbf{OSS (Observation System Supervisor)} supervises the operation of the observatory. It manages configuration parameters, observation scheduling \citep{Shalchian22}, resource allocation, alarm handling, and overall system monitoring. Graphical interfaces and supervisory processes are provided for user interaction \citep{Shalchian16}.

  \item \textbf{TCSS (Telescope Control System Supervisor)} controls the telescope structure and optical elements, including the primary and secondary mirrors. It consists of two major subsystems: the Mount Control System (MCS) \citep{Jafarzadeh16} and the Active Optics System (AOS) \citep{Saeidifar22}.

 \item \textbf{ECS (Enclosure Control System)} operates the dome and its subsystems, including dome azimuth synchronization with the telescope, shutter and louver operation, and wind/moon screen deployment. Dome synchronization is implemented through discrete positioning commands rather than continuous tracking of the telescope's azimuthal motion. The ECS also communicates status and performance information to the TCS.

  \item \textbf{ACS \footnote{This ACS should not be confused with the Active Collimation System (ACS)} (Adapter Control System)} manages the adapter subsystems. It also provides feedback on adapter performance and operational status to the OSS and TCS.

  \item \textbf{ICS (Instrument Control System)} oversees the scientific instruments and manages the associated data acquisition workflows.

  \item \textbf{ILS (Interlock System)} enforces safety by managing interlocks and safety-critical components. It protects both observatory personnel and sensitive equipment \citep{Shokatpour22}.

  \item \textbf{BMS (Building Management System)} supports observatory infrastructure by controlling auxiliary systems including power supply (with emergency generator and UPS), HVAC, fire detection, lighting, and lightning protection. It also handles internal communications and security/access control.
\end{itemize}

\subsection{Pointing and Tracking Performance}

Accurate pointing and stable tracking are among the most critical functions of the telescope \citep{Jafarzadeh22}. The performance of the altitude and azimuth axes plays a key role in achieving these goals. To ensure optimal operation, all structural components (including the top unit, hexapod, struts, center section, fork, M1 cell, rotator, adapter, optical instrument, hydrostatic bearing, base, and pier) must operate coherently as an integrated system.

The Mount Control System (MCS) is responsible for angle measurement, control processes, and sending commands to the servo drives that control the main axes (Altitude, Azimuth, and Rotator). Since other telescope components are mounted on these axes, evaluating their performance provides a strong indicator of the overall system behavior. During testing, feedback was obtained from high-resolution encoders installed on both axes.

\begin{figure*}[t]
\centering
\includegraphics[width=\textwidth]{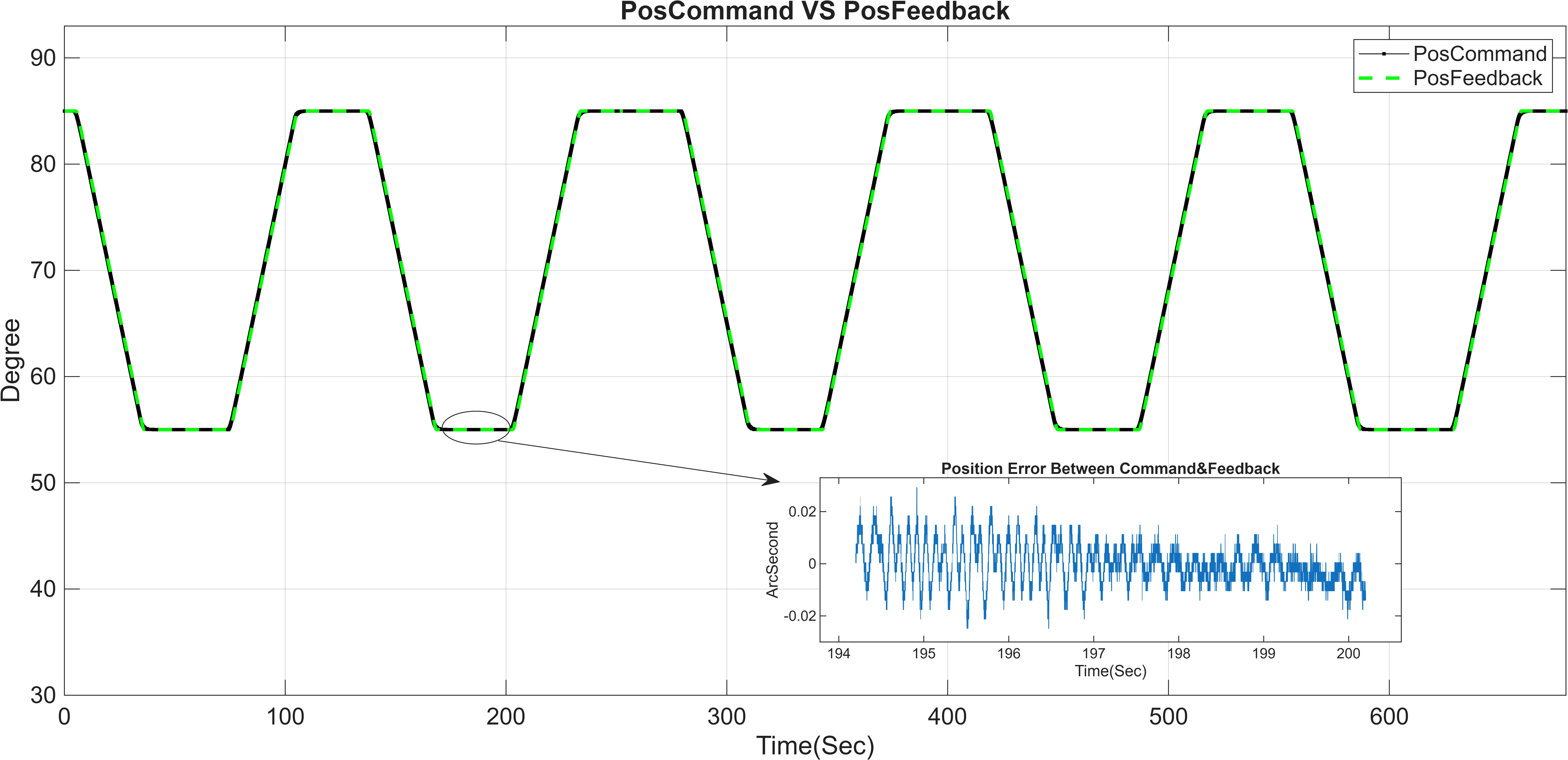}
\caption{Pointing performance of the altitude axis. The commanded position (\textit{PosCommand}, black) and encoder feedback (\textit{PosFeedback}, green) are shown as functions of time, as the axis alternates between commanded positions of $55^\circ$ and $85^\circ$ over five cycles. The inset shows the position errors and fluctuations within the region enclosed by the black ellipse.}
\label{fig:pointing_alt}
\end{figure*}

\begin{figure*}[t]
\centering
\includegraphics[width=\textwidth]{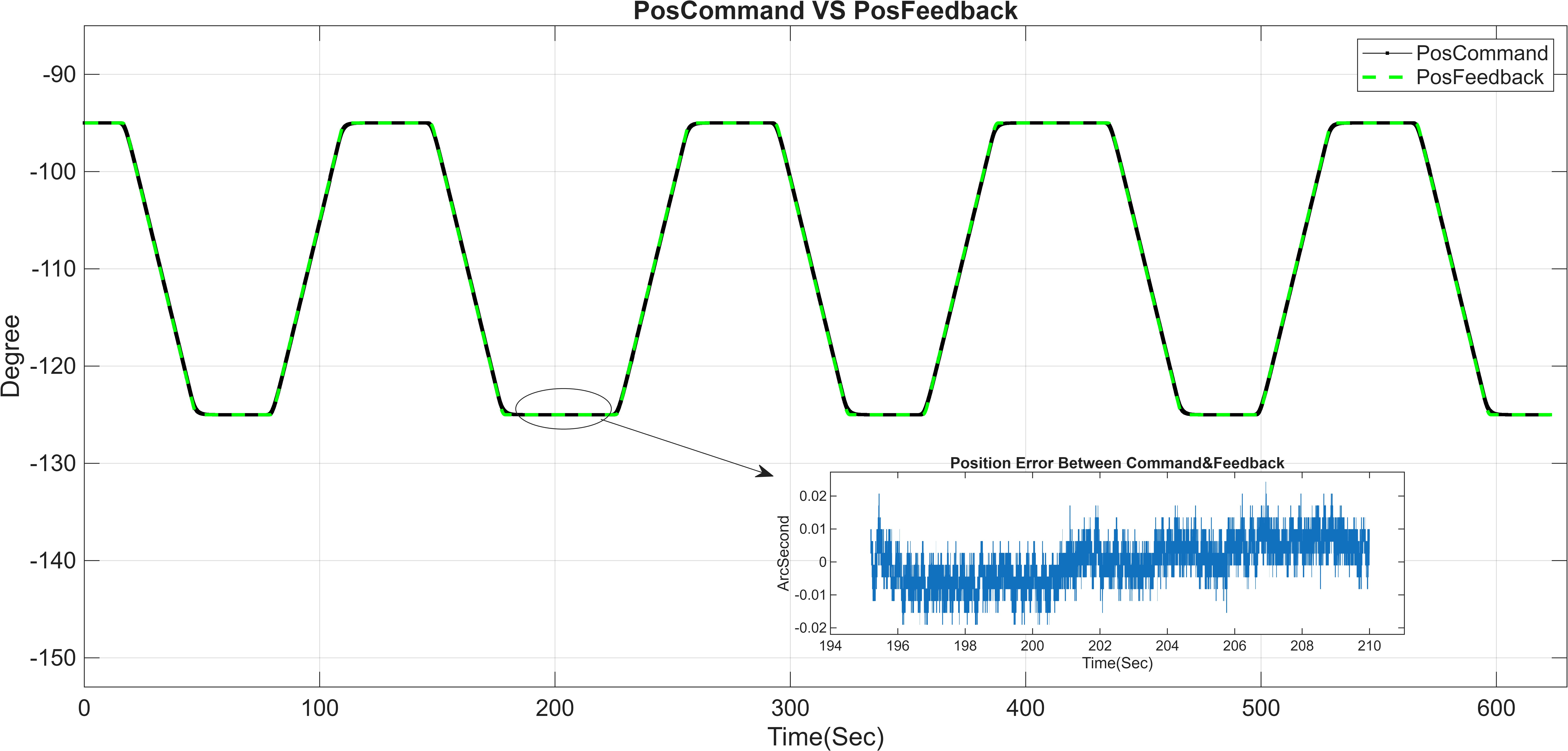}
\caption{Pointing performance of the azimuth axis during repeated movements between $-125^\circ$ and $-95^\circ$. The commanded trajectory (\textit{PosCommand}, black) and the corresponding encoder response (\textit{PosFeedback}, green) are shown for five successive cycles. The inset provides a closer view of the position deviations within the area marked by the black ellipse.}
\label{fig:pointing_az}
\end{figure*}

Figures~\ref{fig:pointing_alt} and~\ref{fig:pointing_az} show the telescope's pointing performance for the altitude and azimuth axes, respectively. Two key criteria, command repeatability and command-following accuracy, were used for evaluation. During the tests, a series of position commands were applied to each axis, and encoder feedback was recorded to compare the commanded and actual positions. As shown in the figures, the encoder feedback position (\textit{PosFeedback}) closely follows the commanded motion (\textit{PosCommand}) in both axes. The consistency of the encoder response across the five test cycles demonstrates the repeatability and reliability of the telescope's pointing performance.

The axis settling time is defined as the time required after a commanded position change for the residual position error to enter and remain within a specified tolerance band around the target position. To evaluate the dynamic response of the telescope positioning system, a step position command with an angular displacement of $0.1^\circ$ was applied to each axis. Using the 2\% settling criterion, corresponding to a tolerance band of $\pm 0.002^\circ$ ($\pm 7.2$ arcsec) around the final commanded position, the settling times were measured to be 151 ms and 138 ms for the altitude and azimuth axes, respectively.

To better illustrate the pointing performance, the full-range position traces in Figures~\ref{fig:pointing_alt} and~\ref{fig:pointing_az} are accompanied by insets showing the position errors and fluctuations within the regions enclosed by the black ellipses. These magnified views highlight the residual deviations around the commanded positions, while the full-range plots show the encoder response during the repeated axis movements.

The tracking performance of the telescope was evaluated under constant velocity commands, as summarized in Tables~\ref{tab:altitude_tracking} and~\ref{tab:azimuth_tracking}. For each test, a constant angular velocity  (1, 15, or 35 arcsec/s, spanning sub-sidereal to super-sidereal rates) was applied, and the corresponding encoder feedback was measured. The system followed the commands closely, with very small deviations from the average velocity. The fluctuation magnitudes, listed in the last column of each table, demonstrate smooth and stable tracking for both axes.

\begin{table*}[ht]
\centering
\caption{Altitude tracking performance at different velocities.}
\begin{tabular}{|l|c|c|c|}
\hline
\textbf{Test} & \textbf{Commanded velocity} & \textbf{Average of Actual Velocity} & \textbf{Fluctuation from Average Value} \\
              & (arcsec/s) & (arcsec/s) & (arcsec/s) \\
\hline
Test 1 & 1 & 1.0001 & 0.018 \\
\hline
Test 2 & 15 & 14.999 & 0.114 \\
\hline
Test 3 & 35 & 35.000 & 0.131 \\
\hline
\multicolumn{3}{|l|}{\textbf{RMS}} & \textbf{0.1001} \\
\hline
\end{tabular}
\label{tab:altitude_tracking}
\end{table*}

\begin{table*}[ht]
\centering
\caption{Azimuth tracking performance at different velocities.}
\begin{tabular}{|l|c|c|c|}
\hline
\textbf{Test} & \textbf{Commanded velocity} & \textbf{Average of Actual Velocity} & \textbf{Fluctuation from Average Value } \\
              & (arcsec/s) & (arcsec/s) & (arcsec/s) \\
\hline
Test 1 & 1 & 1.0001 & 0.039 \\
\hline
Test 2 & 15 & 15.007 & 0.159 \\
\hline
Test 3 & 35 & 35.001 & 0.217 \\
\hline
\multicolumn{3}{|l|}{\textbf{RMS}} & \textbf{0.157} \\
\hline
\end{tabular}
\label{tab:azimuth_tracking}
\end{table*}

\subsection{Autoguiding system and commissioning results}
\label{Autoguide}

The INO340 mount supports two tracking modes: predictive open-loop tracking and closed-loop autoguiding. In predictive open-loop tracking, the apparent motion of the sky is calculated using the geographical coordinates of the observatory, and the corresponding tracking velocity is applied to the telescope motors to compensate for the apparent motion of celestial objects. This mode does not use feedback from the sky or a reference star. Its initial design specification sets an upper tracking-error limit of 5\,arcsec RMS, while the currently achieved tracking accuracy is approximately 1--2\,arcsec RMS. The second mode uses the telescope's off-axis autoguiding system to monitor a reference star and provide feedback corrections to the mount, thereby compensating for residual tracking errors.

The off-axis autoguiding system uses a guide camera to monitor a reference star while the telescope tracks the science target. The guide camera operates within an annular technical field extending from an inner radius of 13\,arcmin to an outer radius of 15\,arcmin. The AG CCD has a pixel size of 3.8\,$\mu$m, which can be binned (4$\times$4) to obtain an effective pixel size of 15.2\,$\mu$m and prevent oversampling. Its plate scale is 4.504\,arcsec\,mm$^{-1}$, and the CCD frame size is 17.7 $\times$ 13.4\,mm, corresponding to a field of view (FOV) of 1.33 $\times$ 1\,arcmin.

During closed-loop autoguiding, the guide-star position is determined from its image centroid, and deviations from the reference position are converted into corrective commands for the telescope axes. Since INO340 is an altitude-azimuth telescope equipped with an actively controlled field rotator, the transformation between the guider coordinate system and the telescope control axes must account for the relative orientations of the guide camera, telescope axes, and rotator. During commissioning, the guide camera was aligned, and the corresponding coordinate transformation and correction parameters were calibrated. The system was subsequently tested on the sky at different telescope positions and rotator angles, with the field rotator operating.

The tracking performance was evaluated through a series of 10-minute sequences, comparing operation with the autoguiding feedback loop disabled and enabled. Tests were performed at telescope elevations between $30^{\circ}$ and $60^{\circ}$, over different azimuth ranges and with varying rotator angles. The RMS displacement of the guide-star position over each sequence was used to assess the tracking performance. With the autoguiding loop disabled, the blind tracking accuracy was approximately 1--2\,arcsec RMS. Enabling closed-loop autoguiding reduced the RMS tracking error to approximately 0.3\,arcsec. Although this represents a substantial improvement, the achieved closed-loop accuracy remains above the target requirement of 0.2\,arcsec RMS over 10 minutes. Further optimization of the guider calibration and control parameters is ongoing.

\begin{figure}
\centering
\includegraphics[width=0.50\textwidth]{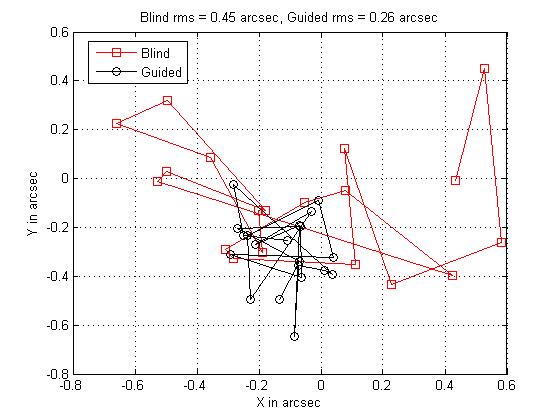}
\caption{Guide-star motion during a representative 10-minute tracking sequence with the autoguiding loop disabled (blind) and enabled (guided). For this sequence, the RMS tracking error is reduced from 1-2 arcsec for blind tracking to 0.3 arcsec with closed-loop guiding.}
\label{fig:Autoguide}
\end{figure}

Figure~\ref{fig:Autoguide} illustrates the improvement obtained with closed-loop autoguiding in a representative 10-minute commissioning sequence. The trajectory with autoguiding enabled is confined to a considerably smaller region around the reference position than that obtained with the feedback loop disabled, demonstrating the effective compensation of residual tracking errors. These results confirm the successful operation of the off-axis autoguiding system together with the telescope field rotator and provide a baseline for further optimization toward the 0.2\,arcsec RMS requirement.

\section{INO340 Imaging Instrument (INOCAM1)} \label{sec:sec7}

\begin{figure*}[t]
    \centering
    \includegraphics[width=0.49\textwidth]{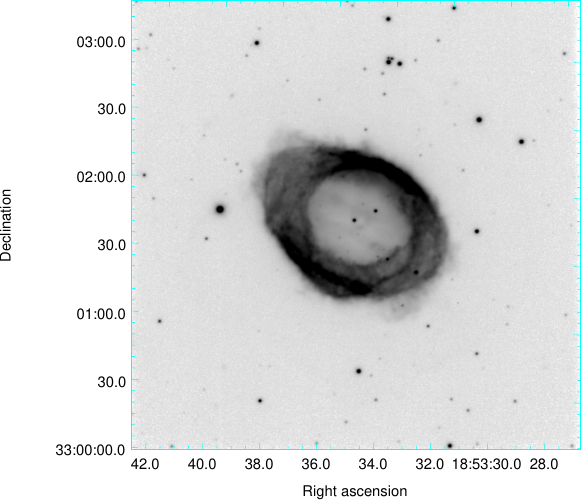}
    \hfill
    \includegraphics[width=0.49\textwidth]{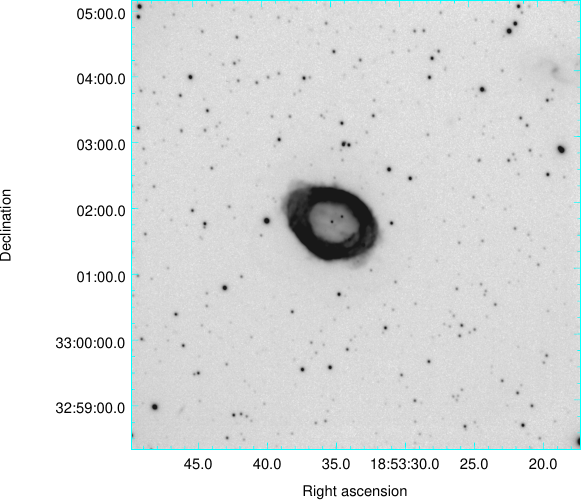}
    
    \caption{$r$-band images of the planetary nebula M57 obtained with the INO340 telescope using INOCAM1. \textit{Left:} observation at the  f/11.25 Cassegrain focus, covering a $\sim 3.3' \times 3.3'$ field of view. \textit{Right:} observation with the focal reducer (f/5.66), doubling the field of view to $\sim 6.6' \times 6.6'$.}
    
    \label{fig:m57}
\end{figure*}

The INO340 telescope is equipped with a Finger Lakes Instrumentation (FLI) Kepler KL4040 scientific CMOS camera at the main Cassegrain focus, designated INOCAM1. It delivers high-sensitivity optical imaging across a $3.3'$ unvignetted field of view, which can be extended to $6.6' \times 6.6'$ at f/5.66 when used in combination with a focal reducer for larger-area imaging. Figure~\ref{fig:m57} illustrates this capability through r-band images of the planetary nebula M57 obtained with and without the focal reducer.

The KL4040 is a front-illuminated, cooled sCMOS camera with $4096 \times 4096$ pixels of $9 \times 9~\mu$m size, providing an imaging area of $36.9 \times 36.9$~mm (diagonal 52.1~mm). The detector achieves a peak quantum efficiency of $\sim 74\%$, a read noise as low as $3.7$~e$^-$ in high-gain mode, a dynamic range of 85.2~dB in HDR, and a full-well capacity of $7 \times 10^{4}$~e$^-$. Three gain modes are available: \textit{High} (sensitivity to faint sources, $\sim 0.5$--$2.5$~e$^-$/ADU), \textit{Low} (suitable for bright regions, $\sim 4.5$--$35.7$~e$^-$/ADU), and \textit{Merge} (combining the two for wide dynamic range). The camera operates with a rolling shutter at frame rates of up to 23~fps, producing 12-bit linear images in high-speed HDR mode. During standard operations the detector is cooled to $-10^\circ$\,C, where the dark current is approximately $0.08$~e$^-$/pixel/s.

INOCAM1 is supported by two complementary filter systems: the Sloan (SDSS) $ugri$ set and the Kron--Cousins $UBVRI$ set. The Sloan filters provide sharply defined passbands tied to the SDSS standard-star network, enabling high-precision photometry in the AB magnitude system, while the Kron--Cousins filters are optimized for silicon CCD detectors and support traditional broadband stellar photometry with minimal inter-filter focus shifts.

\section{The Point Spread Function (PSF)} \label{sec:sec8}

The PSF is an important indicator of image quality, affecting both photometric and astrometric measurements. Here we report PSF measurements from commissioning observations and compare them with the design specifications listed in Table~\ref{tab:performance}.

Observations were conducted at the main Cassegrain focus of the INO340 telescope. To minimize dome seeing, all five louvers were opened, allowing airflow to mitigate thermal turbulence inside the dome. Images were recorded at a sensor temperature ranging from $-10^\circ$ to $-20^\circ$\,C, with a pixel scale of approximately 0.048 arcsec/pixel at the Cassegrain focus. The data analyzed in this section were obtained without the focal reducer, giving a field of view of approximately $3.3' \times 3.3'$.

Imaging was carried out in two Sloan filters ($g$, $r$), with typical exposure times of 120--180~s chosen to achieve a signal-to-noise ratio (S/N) greater than 10 in both the $g$ and $r$ filters. In some cases, shorter exposures were acquired to enable photometry of brighter stars that would otherwise be saturated in the field, while longer integrations in the $r$ filter were used for deep-field observations of galaxies (Table~\ref{tab:1}).

\begin{table*}
\begin{center}
\caption{Summary of INO340 commissioning observations used for the PSF analysis, obtained in the Sloan $g$ and $r$ filters during 2024. The number of stars indicates how many isolated stars were averaged per image; the number of frames is the number of independent images acquired throughout the night and used for the PSF measurement.} \label{tab:1}
\begin{tabular}{llccc}\hline
\hline
Date  & Target   & Number of Stars & Exposure {[}s{]} & Number of Frames \\
\hline
10 Sep & IC10     & 10              & 600              & 4                \\
23 Sep & G9348    & 4               & 11               & 3                \\
01 Oct & BD210607 & 2               & 4                & 1                \\
08 Oct & PSRJ0023 & 5               & 300              & 3                \\
11 Oct & GJ745A   & 10              & 240              & 6                \\
13 Oct & Hilt404  & 3               & 30               & 5                \\
21 Oct & SA2660   & 7               & 10               & 2                \\
22 Oct & NGC6482  & 10              & 200              & 3                \\
30 Oct & NGC2419  & 10              & 80               & 5                \\
11 Nov & NGC205   & 10              & 300              & 6                \\
02 Dec & NGC2419  & 10              & 80               & 2                \\
\hline
\hline             
\end{tabular}
\end{center}
\end{table*}

\begin{figure}
\resizebox{\hsize}{!}{\includegraphics*{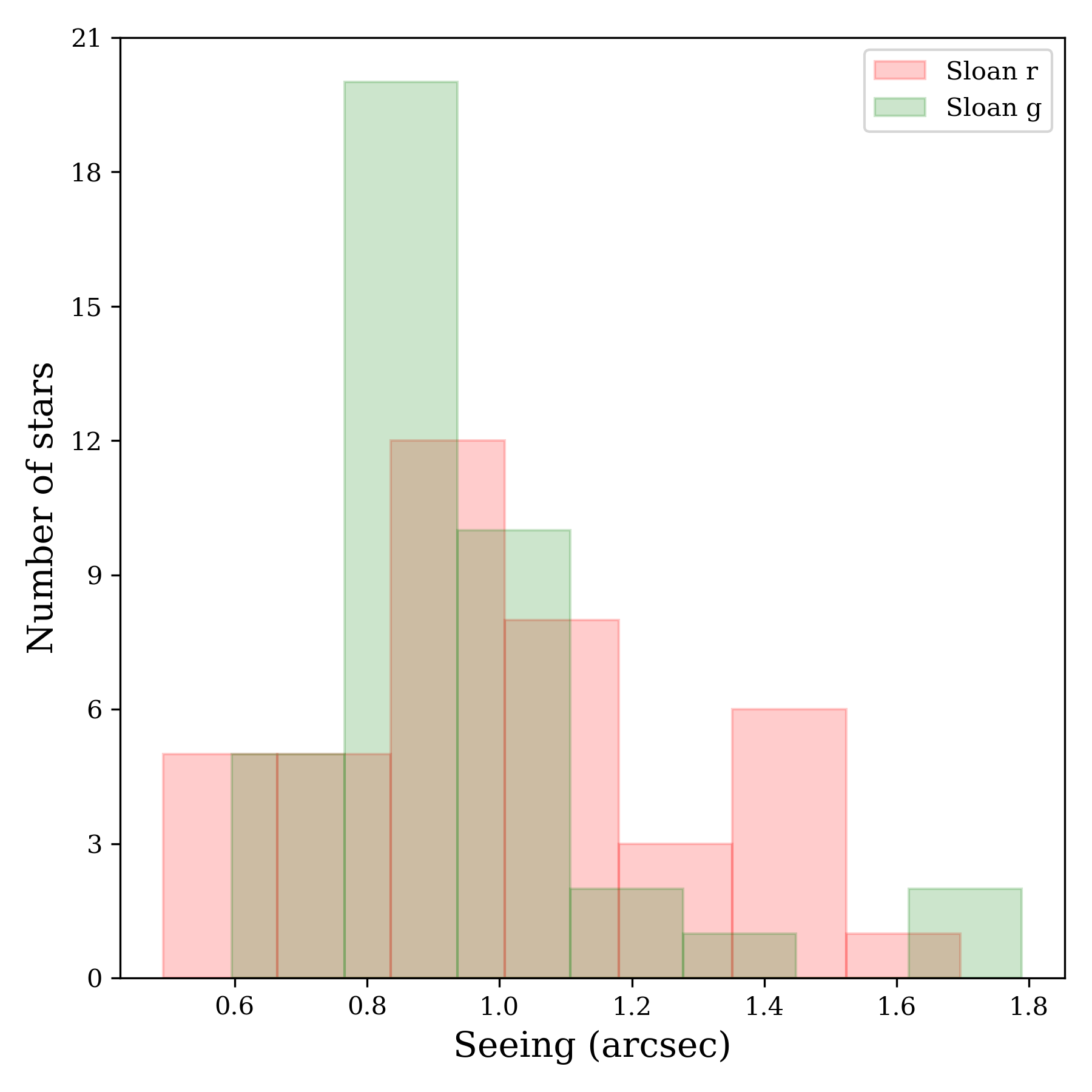}}
\caption{Histograms of the seeing parameter derived from INO340 images in the red and green filters. A total of 40 images obtained over a three-month period were used for this analysis (Table~\ref{tab:1}). The seeing values are derived from stellar image profiles rather than from differential image motion monitor measurements.}
\label{fig:hist}
\end{figure}

The full width at half maximum (FWHM) was measured from 40 images obtained over a three-month commissioning period. For each image, a Gaussian profile was fitted to up to 10 isolated stars, and the average Gaussian FWHM was computed. The resulting values are presented as a histogram in Fig.~\ref{fig:hist}, with separate distributions for the $g$ (green) and $r$ (red) filters. Both distributions peak between 0.8 and 1.0 arcsec, with most measurements falling in the range 0.6--1.2 arcsec, in line with the expected image quality from the telescope design and the mean site seeing of the Gargash summit (Table~\ref{tab:performance}). The two filter distributions overlap closely, with no significant difference detected between $g$ and $r$, consistent with the weak wavelength dependence of atmospheric seeing, which follows $\mathrm{FWHM} \propto \lambda^{-1/5}$ because the Fried parameter scales as $r_0 \propto \lambda^{6/5}$ \citep{Fried66, Roddier81, Hardy98}.

We note that the number of stars and frames used per measurement varies across the dataset (Table~\ref{tab:1}); however, we find no significant dependence of the frame-to-frame FWHM scatter on the number of stars used, indicating that the spread in Fig.~\ref{fig:hist} reflects genuine seeing variability rather than measurement noise.

\begin{figure}
\resizebox{\hsize}{!}{\includegraphics*{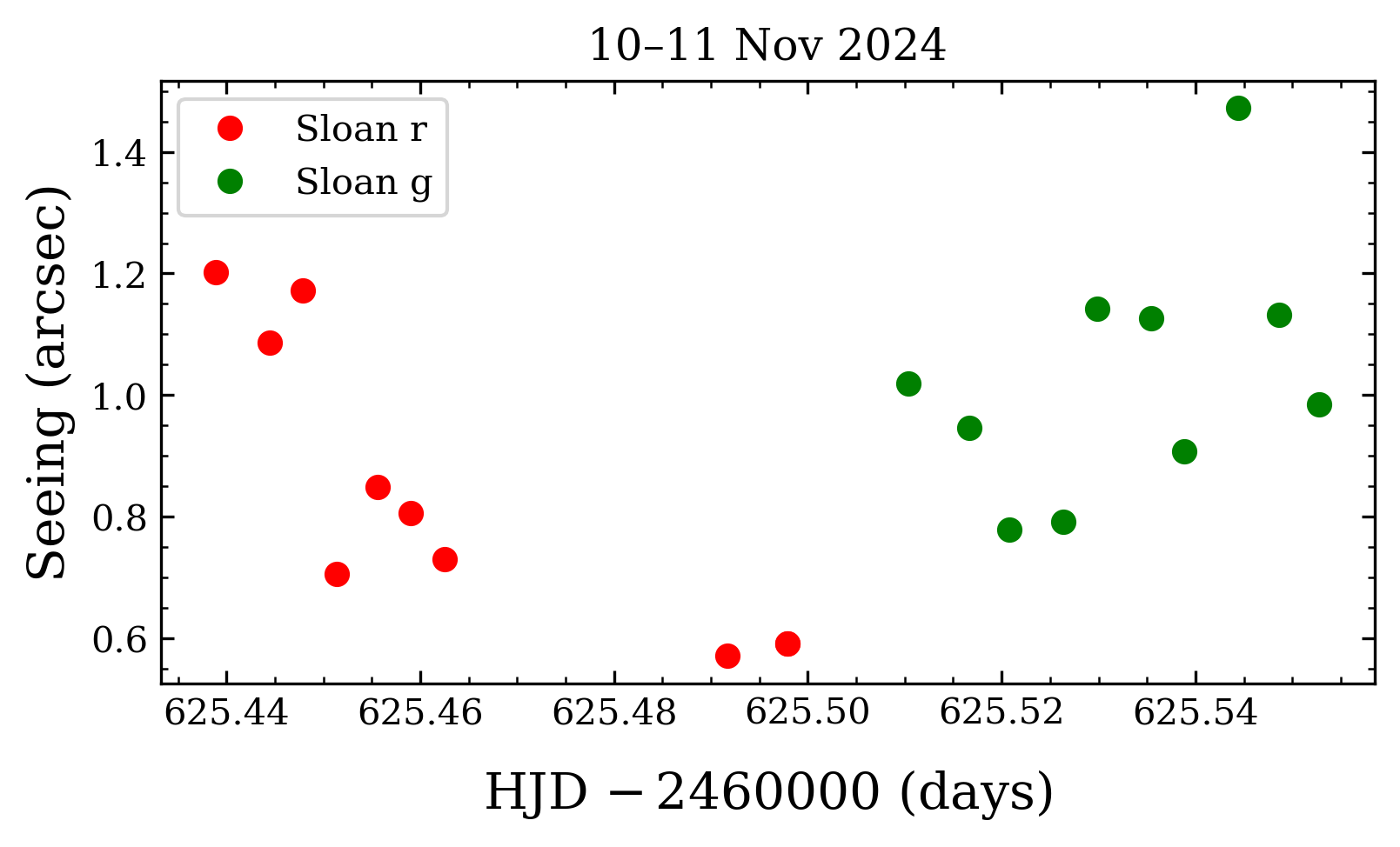}}
\caption{Variation of the seeing during the night of 2024 November 10. Red points show measurements in the Sloan $r$ filter (acquired in the first part of the night), and green points show measurements in the Sloan $g$ filter (acquired in the second part). }
\label{fig:nov11}
\end{figure}

To assess systematic errors and evaluate the accuracy of the reported uncertainties, consistency checks were performed to examine the variation of the PSF over time and across the two filters. Seeing measurements obtained during the night of 2024 November 10 are shown in Fig.~\ref{fig:nov11}, with measurements in the Sloan $r$ filter (red) acquired in the first part of the night, followed by Sloan $g$ filter observations (green) in the second part. The seeing varied between approximately 0.6 and 1.5 arcsec over the $\sim$3-hour period, with no clear systematic trend related to changes in target elevation during the observation.

The PSF analysis presented here primarily characterizes the image quality and its temporal variations during commissioning. Based on the available observations, no noticeable dependence of focus on field position has been identified. However, a systematic, quantitative investigation of the best-focus position across the field of view has not yet been performed. Therefore, the present observations do not allow a quantitative comparison between the observed focus behaviour and the focal-surface curvature predicted by the optical design. Such an analysis would require spatially resolved PSF measurements or dedicated through-focus observations across the field of view.

\section{Error Analysis and Quality Assessment} \label{sec:sec9}

A detailed error analysis was performed to assess the image quality of our observations using a 96~s $r$-band exposure of PSR\,J2215+5135 obtained on 2024 September 9--11. The data were subsequently subjected to astrometric and photometric analyses. The reduction process incorporated more than 50 bias frames and 9 flat-field frames to ensure accurate calibration, together with dark-current correction.

\begin{figure}
\centering
\includegraphics[width=0.50\textwidth]{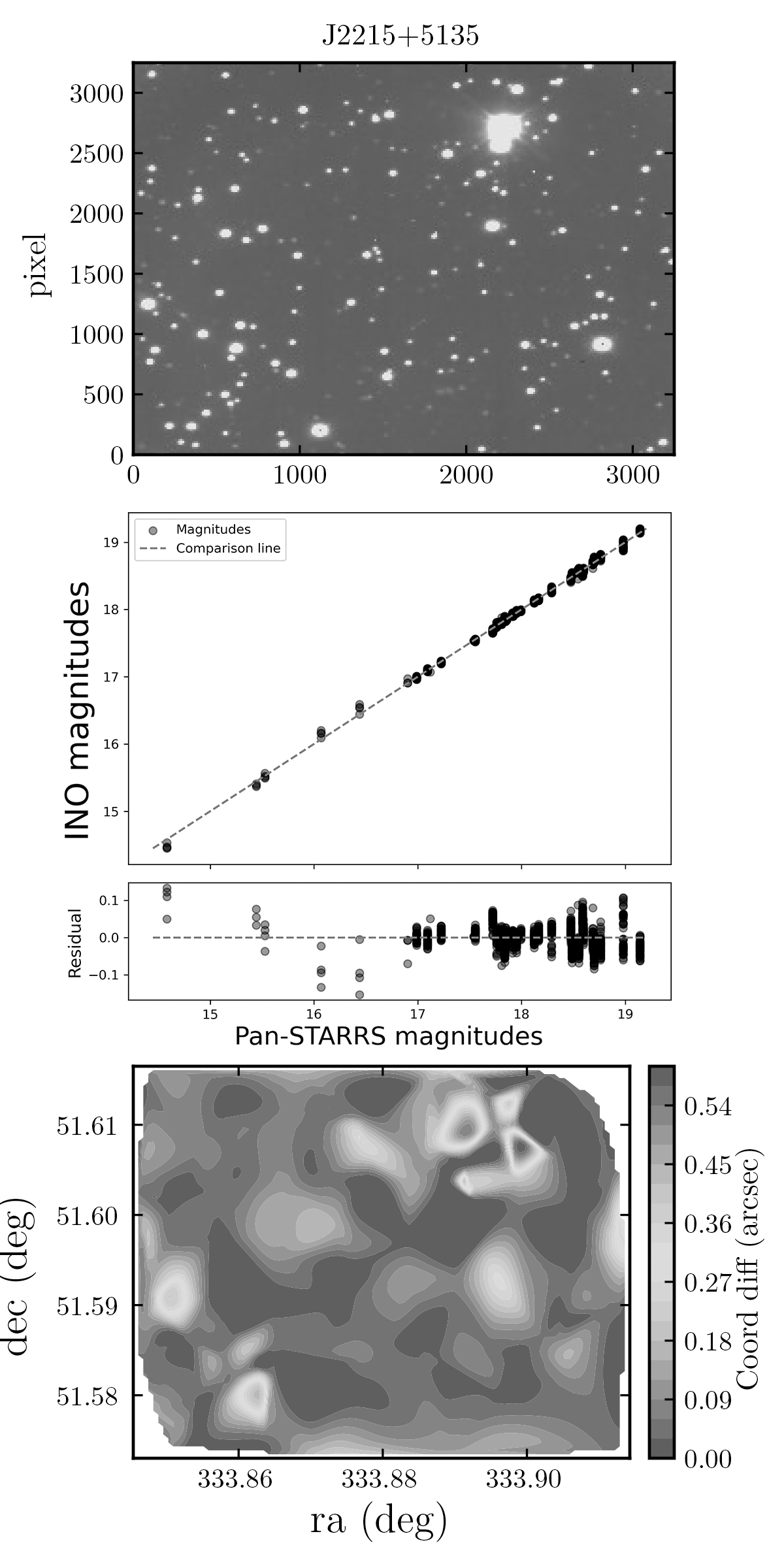}
\caption{Astrometric and photometric quality assessment for PSR\,J2215+5135. \textit{Upper:} 96~s $r$-band exposure of the target field. \textit{Middle:} Comparison of measured magnitudes with Pan-STARRS values, showing an RMS scatter of $\sigma = 0.03$~mag along the 1:1 line. \textit{Lower:} Spatial map of positional differences between our measurements and Gaia DR3 coordinates across the field, with an average offset of $\sim 0.25$~arcsec.}
\label{fig:ino_J22215}
\end{figure}

To verify the photometric accuracy, the derived magnitudes were compared with Pan-STARRS values (Fig.~\ref{fig:ino_J22215}, middle panel). The magnitude residuals for all detected objects showed an RMS scatter of $\sigma = 0.03$~mag, confirming good consistency between our measurements and the Pan-STARRS photometry. Pan-STARRS was used for photometric zero-point calibration, whereas Gaia DR3 was used as the astrometric reference catalog throughout our astrometric analysis.

As shown in the lower panel of Fig.~\ref{fig:ino_J22215}, most sources have positional differences of less than 0.2~arcsec. In some regions of the field, the differences reach $\sim 0.54$~arcsec, with an average offset of about 0.25~arcsec across the field.
 The larger residuals are localized to small regions near saturated bright stars, where the number of reliable astrometric matches is reduced, resulting in locally less constrained astrometric solutions. These regions do not affect our scientific analysis. The achieved astrometric accuracy is also substantially better than the telescope's original design expectation listed in Table \ref{tab:performance}.

A refined astrometric solution was subsequently obtained using SExtractor/SCAMP (Sect. \ref{sec:black_widow}), employing a fourth-degree polynomial distortion model in image coordinates and a second-degree focal-plane distortion model. Following this global astrometric correction, most sources show residuals below 0.1 arcsec, with a maximum residual of 0.2 arcsec. Astrometric solutions were determined independently for individual frames and observing nights, rather than applying a single fixed distortion solution across different nights.

These data were obtained during the telescope commissioning phase, before the engineering correction of coma and astigmatism, when the active optics had not yet been fully optimized, leaving minor residual aberrations in the delivered image. Nevertheless, the optical performance was already close to the design specifications, with the image quality dominated by the atmospheric seeing rather than by the telescope optics. 
The purpose of this analysis was to assess the astrometric performance under these initial commissioning conditions. Following the engineering correction of the optical distortions, substantially improved and stable astrometric performance was achieved, as reported in \citep{2026arXiv261134325F}.

\section{Early Science Program and Commissioning Results} \label{sec:sec10}

The scientific mission of the Iranian National Observatory is organized around four major research themes: 

\begin{enumerate}
    \item Studies of the Solar System and the detection of exoplanets;
    \item Investigation of the interstellar medium, star formation, and stellar evolution;
    \item Formation and evolution of galaxies, including the roles of dark matter and dark energy; 
    \item Time-domain and transient astrophysical phenomena.
\end{enumerate}
  
The 3.4\,m INO telescope has been designed to address these topics through both targeted observations and long-term survey programs.

Achieving these scientific goals requires not only a well-designed telescope and instrumentation, but also reliable data reduction procedures, accurate calibration, and validated system performance. For this reason, the early operational phase of INO340 has focused on a combination of commissioning activities and pilot science programs. These efforts are intended to verify the optical quality of the telescope, assess site conditions, establish data-processing pipelines, and demonstrate the scientific capabilities of the facility across a range of astrophysical applications.

This section presents key elements of this early science and commissioning phase. First, the data reduction strategy developed for INO340 observations is outlined, providing the foundation for all subsequent scientific analyses (Section \ref{sec:data_reduction}). Next, a detailed example of high-precision photometry is presented through observations of the redback \citep{Roberts13, Strader19} pulsar PSR\,J2215+5135, demonstrating the time-resolved photometric performance of the telescope (Section~\ref{sec:black_widow}). A representative scientific program on resolved stellar populations in the nearby starburst galaxy IC\,10 is then presented, illustrating the telescope's capability for studies of star formation history, chemical evolution, and stellar variability in Local Group galaxies (Section~\ref{sec:nearby_galaxies}). Finally, optical follow-up observations of the long-duration gamma-ray burst GRB\,251013C are described, showcasing the telescope's role in time-domain and transient astrophysics (Section~\ref{sec:grb}).

\subsection{Data Processing Pipeline Development}
\label{sec:data_reduction}

A Python-based data reduction pipeline has been developed for the calibration and processing of photometric imaging observations obtained with the INOCAM1 camera on the INO340.  The pipeline makes use of \texttt{astropy} and its affiliated packages, which provide a robust foundation for astronomical data analysis. In particular, the core \texttt{astropy} package offers essential functionality for FITS file handling, world coordinate systems, physical units, and table I/O, widely used in astronomical data reduction workflows \citep{Robitaille2013,PriceWhelan2018,Astropy22}.

The calibration stage of the pipeline is now fully developed and is responsible for the primary preprocessing of raw detector frames. This includes automatic modification and standardisation of FITS headers, hot-pixel identification and masking, and the application of bias, dark, and flat-field corrections. In addition, the pipeline provides the option to perform two-dimensional background modelling and subtraction to correct for spatial variations in the sky background, thereby improving the quality of the final reduced images.

These calibration procedures are implemented using established Astropy-affiliated packages. Detector-level corrections are carried out using the \texttt{ccdproc} package \citep{Craig2017}, while background estimation and source detection utilities are provided by the \texttt{photutils} package \citep{Bradley2019}. Together, these tools form a consistent and extensible framework for reliable image calibration.


\begin{figure*}[ht!]
\centering
    \includegraphics[width=.9\linewidth]{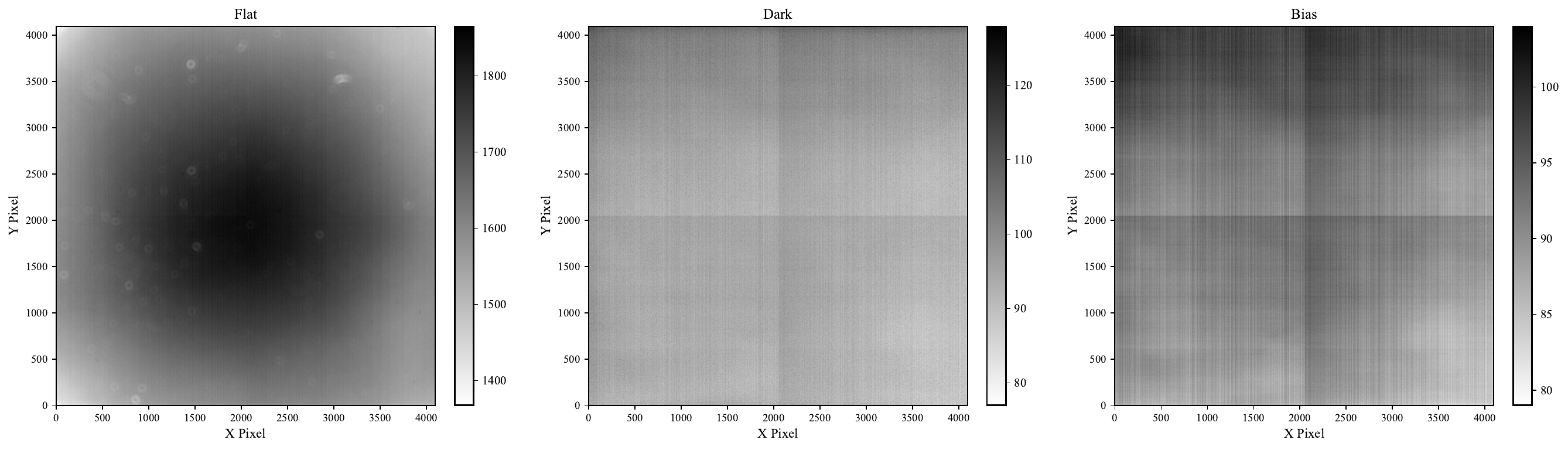}
    \caption{Examples of the master calibration  frames used in the pipline, {\it Left} : master flat frame, {\it Middle} : master dark frame, {\it Right} : master bias frame}
\label{fig:calibration_frames}
\end{figure*}

\begin{figure*}
\centering
\includegraphics[width=.8\linewidth]{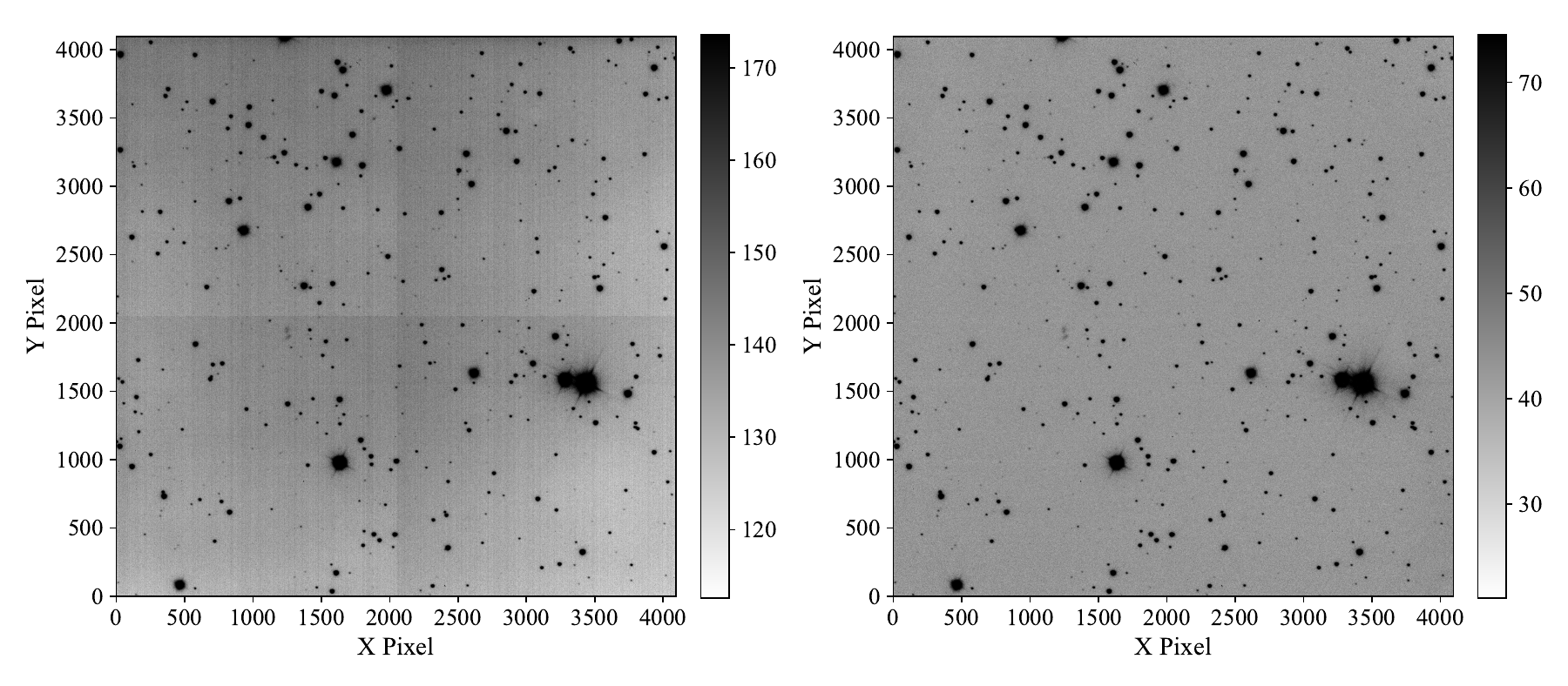}
\caption{Example of the initial image calibration steps performed by the pipeline. The left panel shows the raw frame from the detector, and the right panel shows the same frame after bias, dark, and flat-field corrections.}
\label{fig:calibration_steps}
\end{figure*}

Examples of the master calibration frames produced by the pipeline are shown in Fig.~\ref{fig:calibration_frames}, and an example of a raw science frame before and after applying these corrections is shown in Fig.~\ref{fig:calibration_steps}.

At its current stage of development, the pipeline is fully implemented in Python and can be executed independently from the command line. It is designed in a modular fashion, allowing users to flexibly enable or disable individual calibration steps and to control which intermediate or final data products are stored. This flexibility is particularly important during the commissioning phase of the instrument, where ongoing adjustments to the detector and observing setup may affect the optimal calibration strategy. In such cases, rigid application of standard reduction procedures may introduce systematic errors, and a configurable workflow ensures more robust and adaptable data processing.

The pipeline operates directly on directories of raw science and calibration frames, using FITS header metadata to automatically determine and apply the appropriate reduction steps. The resulting output consists of fully calibrated science images that are suitable for subsequent scientific analysis.

\subsection{High-Precision Photometry for Telescope Commissioning}
\label{sec:black_widow}

\begin{figure}
\centering
\includegraphics[width=0.50\textwidth]{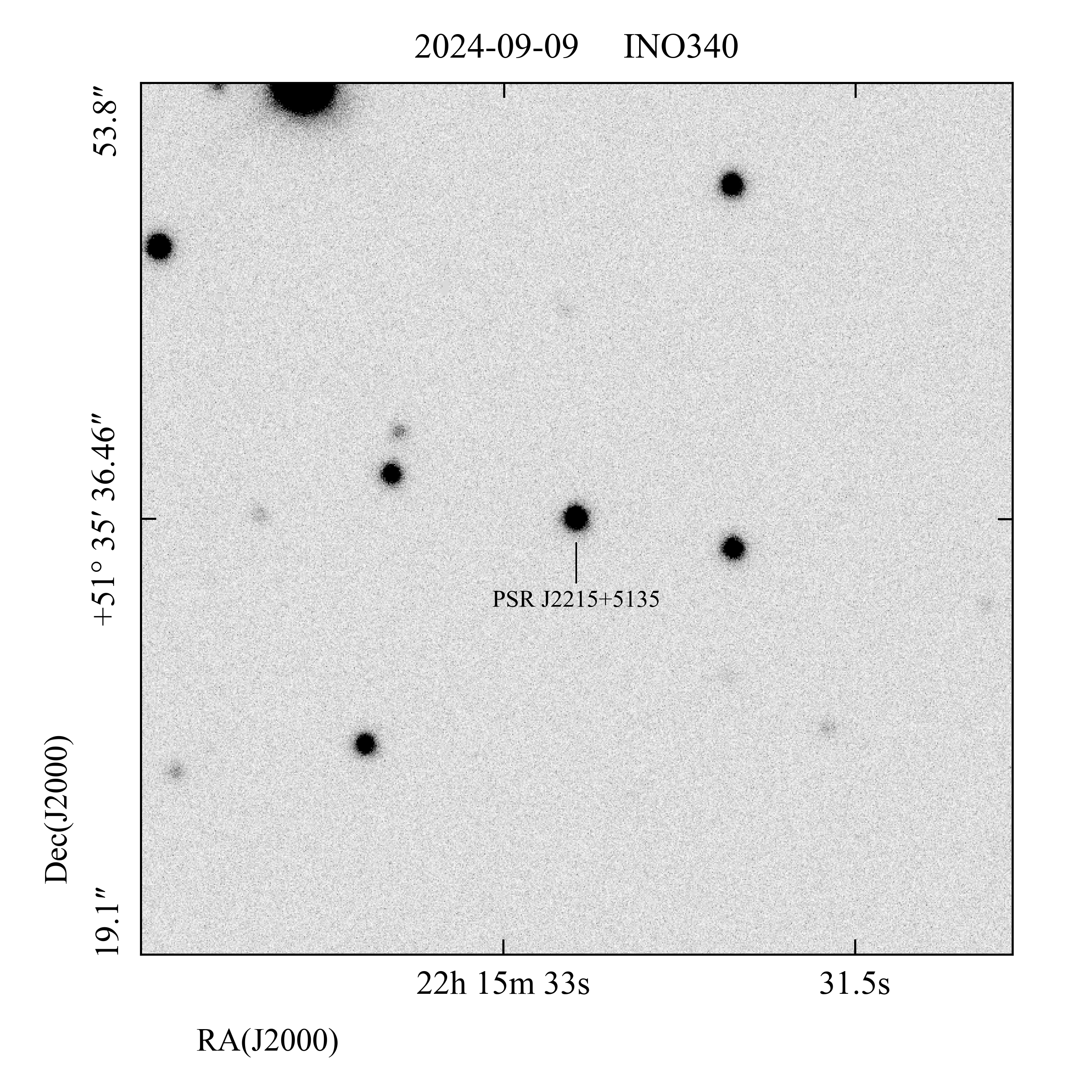}
\caption{Redback Pulsar J2215+5135, observed in the g band with INO340, this image is obtained by image stacking of 10 frames with 100\,s exposure time for each frame.}
	\label{fig:ino_J22215+5135}
\end{figure}

To evaluate the photometric performance of INO340, repeated observations of the pulsar PSR J2215+5135 were conducted between September and November 2023 and again in September 2024 (Figure~\ref{fig:ino_J22215+5135}). The observations also provide a larger dataset for investigating the system and refining the neutron star mass measurement.

PSR J2215+5135 is a 2.61\,ms pulsar with an orbital period of 4.14\,hr, the shortest known among Galactic field redbacks \citep{Hessels2011}. Its X-ray luminosity is $L_X \sim 10^{32}$\,erg\,s$^{-1}$ \citep{Linares2018}, while its optical light curve exhibits orbital variability of $\sim 1.5$\,mag in the $V$ band (18.7--20.2\,mag), associated with irradiation of its companion \citep{Breton2013, Schroeder2014}. Optical light-curve modeling provides constraints on the orbital inclination and neutron star mass \citep{Shahbaz1998, Casares2006, vanKerkwijk2011}. Previous observations with the WHT, IAC-80, GTC, McGraw--Hill, and Hiltner telescopes \citep{Linares2018, Schroeder2014, Romani2015} yielded neutron star mass estimates ranging from 1.6 to 2.5\,$M_\odot$. The more recent analysis by \citet{Linares2018}, combining WHT-ISIS spectroscopy and GTC-OSIRIS photometry, reported a neutron star mass of $2.27 \pm 0.15\,M_\odot$ and a companion mass of $0.33\,M_\odot$.

The observations obtained during the early commissioning phase in September and November 2023 did not meet the required photometric precision (see Section~\ref{sec:sec9}). They were therefore repeated over three photometric nights, from September 9 to 11, 2024. Imaging in the SDSS $g$, $r$, and $i$ filters covered a complete orbital period ($\sim$4.1\,hr) without interruption, with all exposures acquired at low airmass. Bias, dark, and flat-field calibration frames were obtained using the same exposure times as the corresponding science frames. Dark frames with exposure times of 15\,s and 600\,s were also included as separate reference exposures; no scaling of dark frames was applied. The data were reduced using the Python pipeline described in Section~\ref{sec:data_reduction}.

PSF photometry was performed with \texttt{photutils}, using models constructed from bright, isolated, unsaturated stars in each frame. Atmospheric extinction corrections were applied individually, and the sky background was estimated using a new method described in \citep{2026arXiv261134325F}. The resulting photometry achieved a precision of $\sim 0.03$\,mag, suitable for orbital light-curve modeling.

\begin{figure*}
\centering
\includegraphics[width=0.86\textwidth]{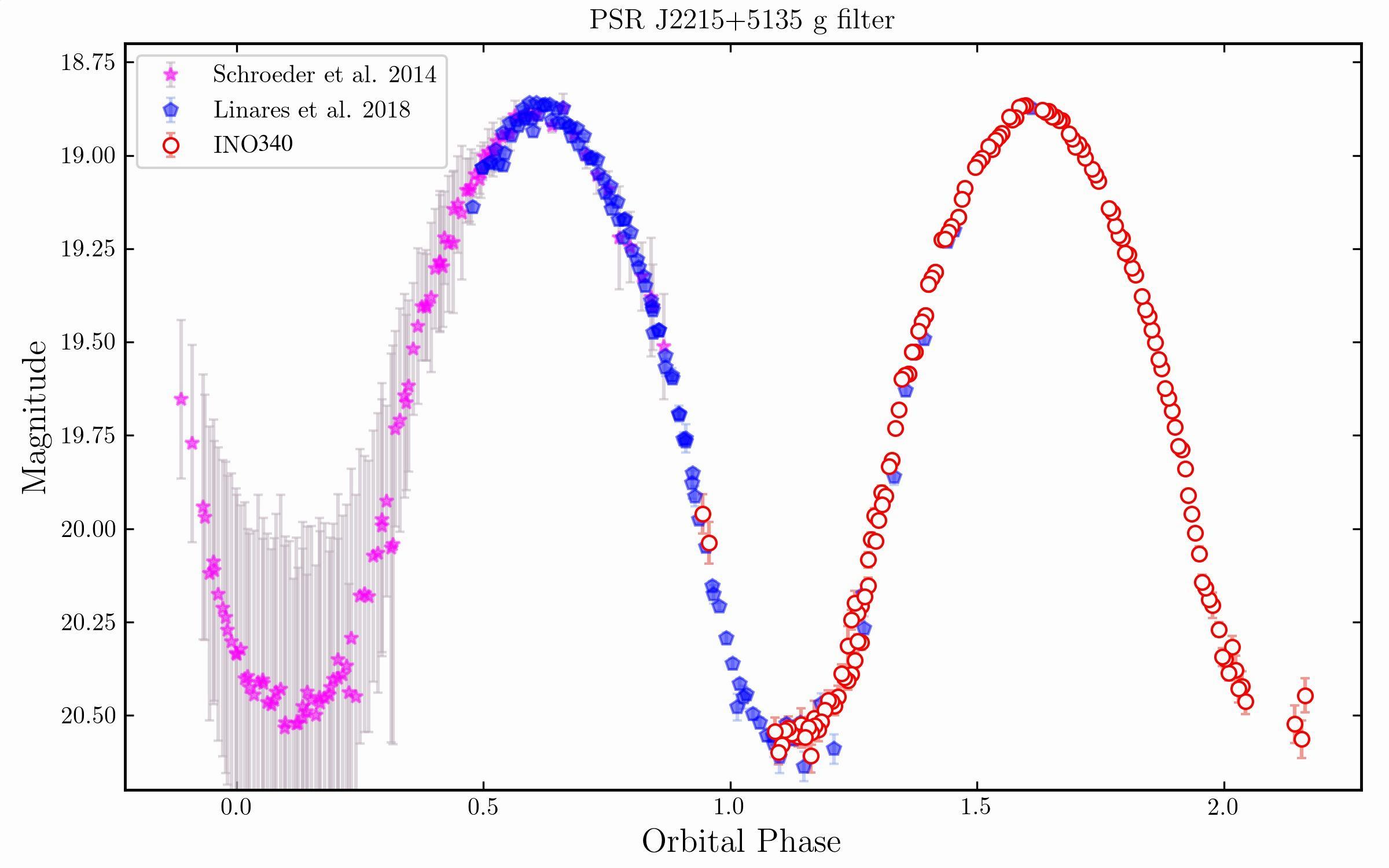}
\caption{Comparison of orbital light curves of PSR\,J2215+5135 in the $g$ filter. Pink stars: data from \citet{Schroeder2014}. Blue pentagons: WHT data from \citet{Linares2018}. Red circles: INO340 measurements. Error bars indicate 1-$\sigma$ uncertainties. The three datasets are plotted side by side (offset by integer orbital phase) to enable direct comparison of the light-curve shape across observing campaigns.}
\label{fig:ino_BW}
\end{figure*}

Figure~\ref{fig:ino_BW} compares the INO340 $g$-band measurements with the photometry of \citet{Schroeder2014}, transformed to the SDSS system following \citet{Jordi2006_2}, and the GTC and WHT observations reported by \citet{Linares2018}. The orbital variability is consistent across the datasets, while the INO340 observations provide additional phase coverage in the $g$, $r$, and $i$ filters. This demonstrates the telescope's capability for high-precision time-series photometry of variable compact binaries.

\subsection{Resolved stellar populations in nearby galaxies}
\label{sec:nearby_galaxies}

The Local Group (LG) provides an important laboratory for studying galaxy formation and stellar evolution through observations of individual stars \citep{Tolstoy09}. Its diverse galaxy populations span more than six orders of magnitude in mass, with different morphologies, star formation histories, and metallicities \citep{Mateo98, Tolstoy09, McConnachie12}. These studies have been conducted with facilities including the Hubble Space Telescope (HST; \citealt{Dalcanton09, Williams21, Smercina23}), ground-based optical and near-infrared telescopes, and, more recently, the James Webb Space Telescope (JWST; \citealt{Weisz24, McQuinn24}). Mid-size ground-based telescopes also contribute through wide-field monitoring of luminous evolved stars \citep{Macri01, Javadi11, Pellerin11, Lee24, 2026MNRAS.tmp.2005A}.

Asymptotic giant branch (AGB) stars, with initial masses of approximately $0.8 \lesssim M/M_{\odot} \lesssim 8$, are luminous ($\sim 10^{3}$--$6 \times 10^{4}\,L_{\odot}$) and cool ($T_{\rm eff} \sim 3000$--$4500$\,K) evolved stars \citep{Habing2003}. Together with red supergiants (RSGs), they trace stellar populations with ages from $\sim 100$\,Myr to $\sim 10$\,Gyr. Their luminosities provide constraints on initial stellar masses and, consequently, on the star formation histories (SFHs) of resolved galaxies. This method was developed and calibrated by \citet{2011MNRAS.414.3394J} and subsequently applied to numerous nearby galaxies \citep[e.g.,][]{2019MNRAS.483.4751H, 2021ApJ...910..127N, 2023ApJ...948...63A, Mahani23, 2026ApJ..1012...11K}. AGB stars also undergo radial pulsations \citep[e.g.,][]{1998A&A...338..592W, 2003MNRAS.342...86W}, driving mass-loss rates up to $\sim 10^{-4}\,M_{\odot}\,{\rm yr^{-1}}$. They can return up to $\sim 80\%$ of their initial mass to the interstellar medium \citep{2005A&A...438..273V}, making them important contributors to galactic chemical enrichment and dust production \citep{2013MNRAS.432.2824J, Mahani25, Mahani26}.

Long-period variables (LPVs) are particularly useful for identifying and characterizing AGB stars. Their large optical pulsation amplitudes facilitate their detection and period determination, while multi-epoch photometry provides information on stellar variability, circumstellar dust, and mass loss \citep{Abdollahi26}. Despite these advantages, dedicated long-term optical monitoring across the full range of nearby galaxies remains limited. Previous observations with the Isaac Newton Telescope (INT) initiated such surveys, but the available epochs were insufficient for robust LPV identification and period determination \citep{2020ApJ...894..135S}. The excellent seeing and temporal coverage achievable with INO340 provide an opportunity to extend these studies to crowded regions and a broader sample of nearby galaxies.

As a demonstration of this capability, we present observations of IC\,10, the nearest starburst dwarf irregular galaxy in the LG. Its star formation rate is estimated at $0.02$--$0.04\,M_{\odot}\,{\rm yr^{-1}}$ \citep{2010A&A...520A..55Y}, and its numerous Wolf--Rayet stars and prominent H{\sc ii} regions indicate recent and ongoing star formation \citep{Mateo98}. These properties make IC\,10 a useful target for investigating evolved stellar populations and their contribution to the galaxy's evolution.

An $i$-band image of IC\,10, obtained on 2025 September 11 with a total exposure time of 10\,min and covering a $3.3 \times 3.3$~arcmin$^{2}$ field, is shown in Fig.~\ref{fig:ino_ic10_i}. The corresponding $g$- and $r$-band images are presented in Appendix~\ref{sec:appnx1}. The observations were reduced using the pipeline described in Section~\ref{sec:data_reduction}.

\begin{figure*}
\centering
\includegraphics[width=\linewidth]{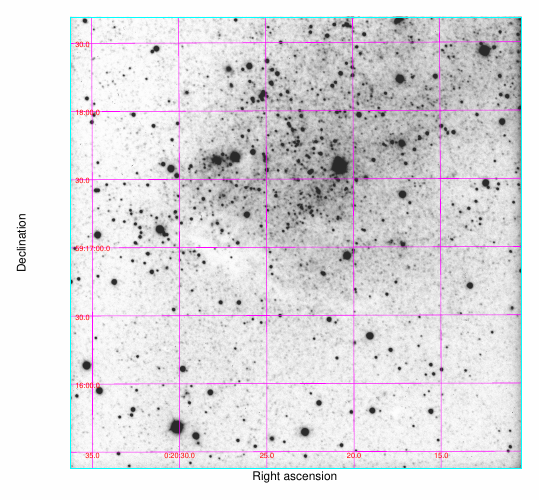}
\caption{$i$-band image of IC\,10 obtained with the INO340 telescope. Total exposure time of 10~minutes acquired on 2025 September 11, covering a $3.3 \times 3.3$~arcmin$^{2}$ field of view. The image shows the ability of INO340 to resolve individual stars across this galaxy, including the bright AGB and RSG populations that trace its star formation history.}
\label{fig:ino_ic10_i}
\end{figure*}

PSF photometry was performed using \textsc{daophot}/\textsc{allstar} \citep{1987PASP99191S}. PSF models were constructed from bright, isolated, unsaturated stars after subtracting their neighbours. The model stars were assessed using their $\chi$ and sharpness parameters, and the resulting PSF-subtracted images were inspected to remove poorly fitted sources. The final catalogs contain 11{,}322, 2{,}754, and 8{,}354 sources in the $g$, $r$, and $i$ bands, respectively. The differences in source counts reflect the seeing conditions, which were 0.72, 1.44, and 0.82\,arcsec in the respective bands. Aperture corrections were determined using \textsc{daogrow} \citep{Stetson90}, and non-stellar sources were removed using $\chi < 3$. Photometric zero points were determined from standard star fields, with airmass-dependent extinction corrections derived from the same observations (Javadi et al. 2026, in preparation).

\subsubsection{Photometric Evaluation}

Photometric completeness was evaluated using artificial star tests with \textsc{daophot}/\textsc{addstar} \citep{1987PASP99191S}. A total of 2500 artificial stars were added in five independent trials, in 0.5\,mag bins spanning $\sim 16.5$--25.5\,mag in the $r$ and $i$ bands and extending to $\sim 26.5$\,mag in the $g$ band. The recovery fractions were determined by repeating the original detection and photometry procedures and matching the recovered sources to the input catalogs.

\begin{figure}
\centering
\includegraphics[width=\linewidth]{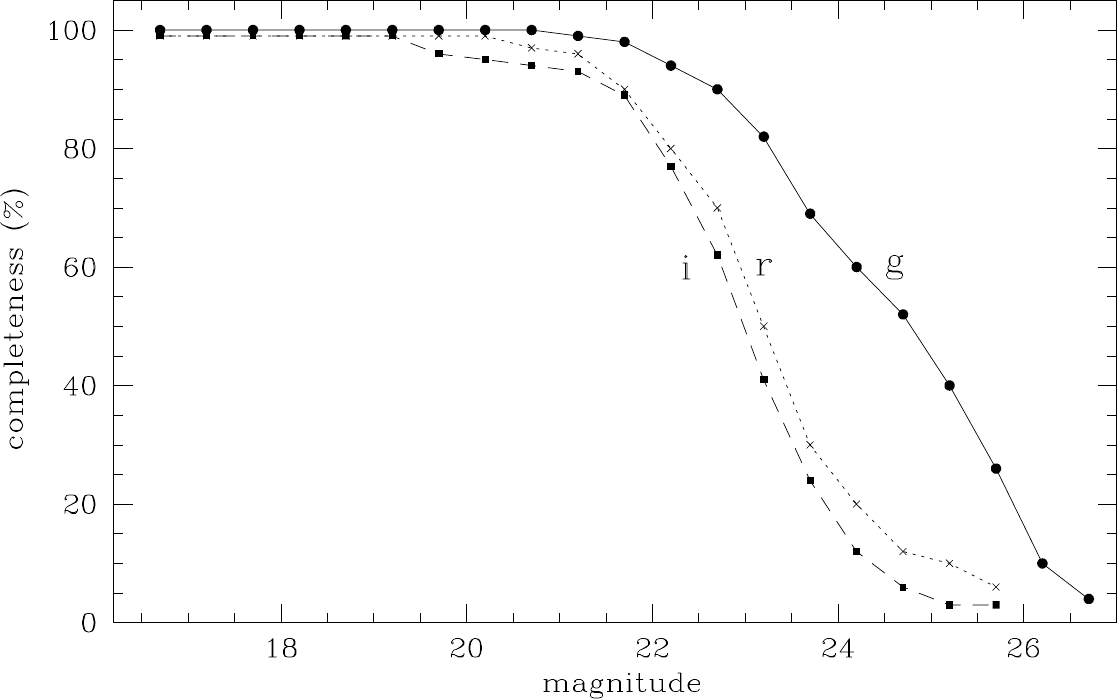}
\caption{Photometric completeness as a function of magnitude in the $g$ (filled circles, solid line), $r$ (crosses, dotted line), and $i$ (filled squares, dashed line) bands of IC\,10, derived from artificial star tests.}
\label{fig:comp}
\end{figure}

\begin{figure}
\centering
\includegraphics[width=\linewidth]{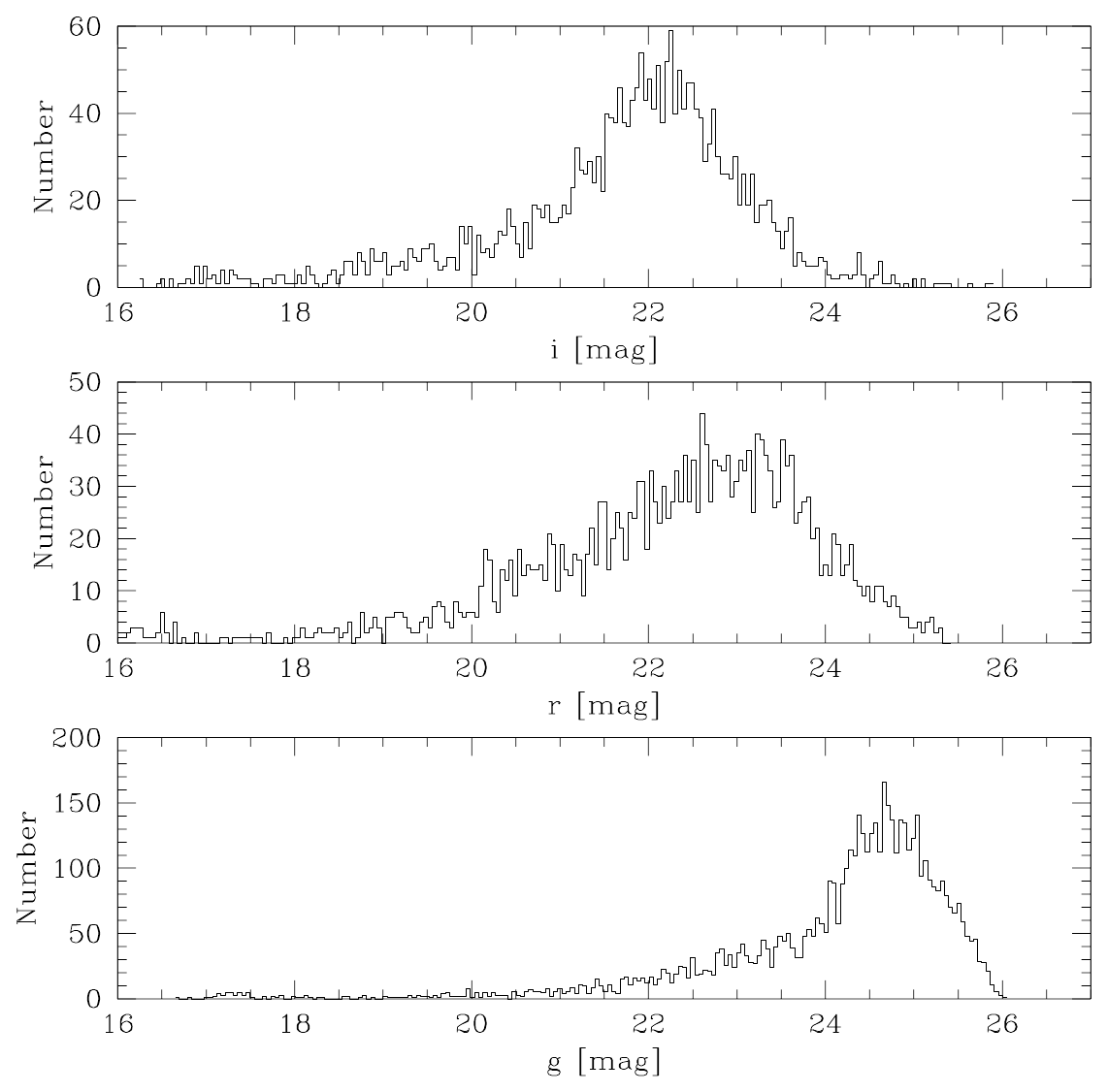}
\caption{Magnitude distribution of sources detected in IC\,10 with INO340 in the $i$ (top), $r$ (middle), and $g$ (bottom) bands.}
\label{fig:mag_his}
\end{figure}

As shown in Fig.~\ref{fig:comp}, the catalog is essentially complete down to $g \sim 21$\,mag, $r \sim 19.5$\,mag, and $i \sim 19.5$\,mag, and remains more than 80\% complete down to $g \sim 23.2$\,mag, $r \sim 22.2$\,mag, and $i \sim 22.0$\,mag. The 50\% completeness limits are $g \sim 24.6$\,mag, $r \sim 23.4$\,mag, and $i \sim 23.0$\,mag. For comparison, the TRGB and TAGB are located at $i \sim 22.5$ and $i \sim 18.83$\,mag, respectively, before extinction correction. The magnitude distributions of the detected sources peak near the completeness limits, at $i \sim 22$, $r \sim 23$, and $g \sim 24.5$\,mag (Fig.~\ref{fig:mag_his}).

\subsubsection{Color--Magnitude Diagrams}
\label{sec:cmd}

\begin{figure*}
\centering
\begin{minipage}[t]{0.48\linewidth}
    \includegraphics[width=\linewidth]{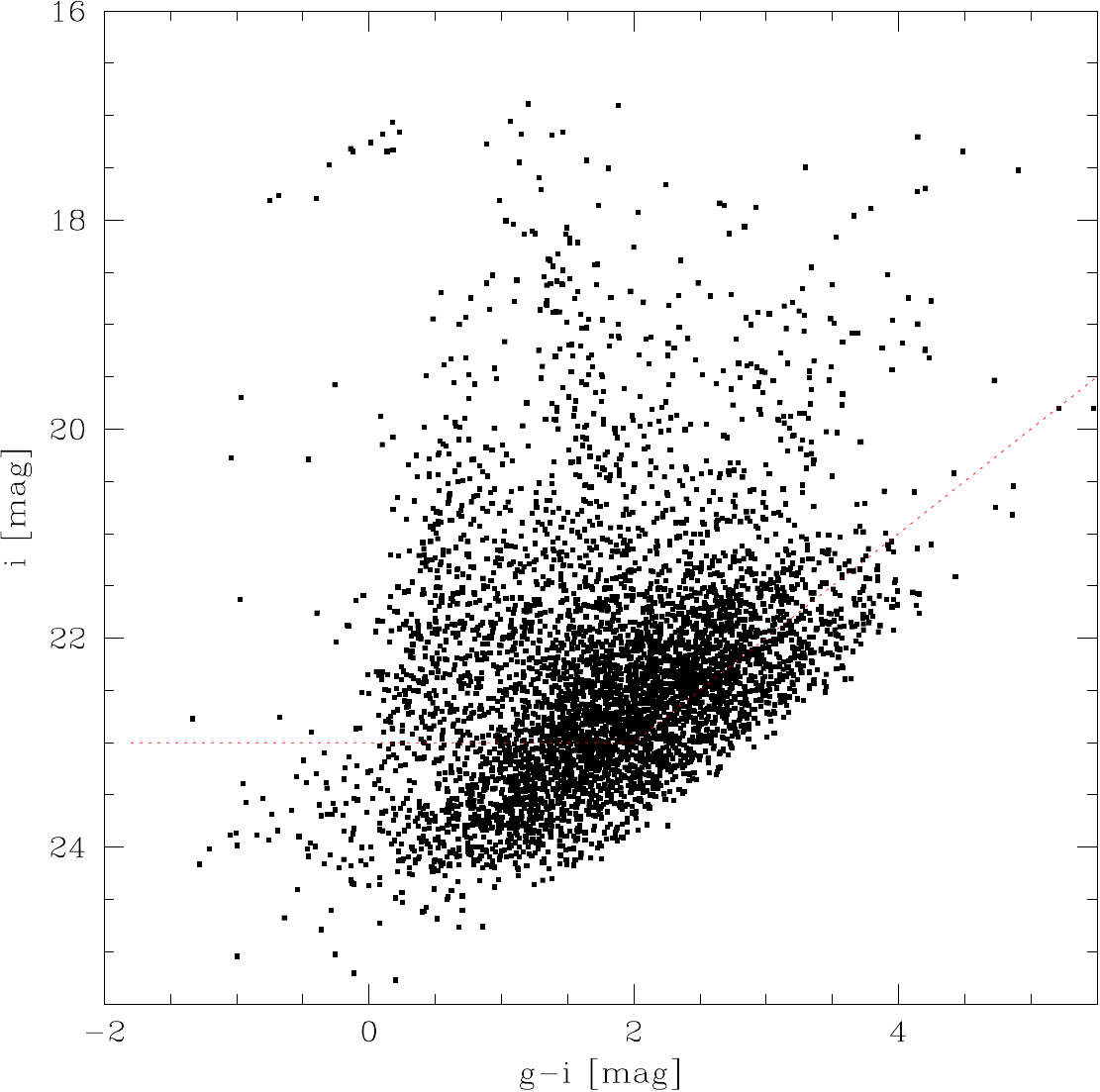}
\end{minipage}
\hfill
\begin{minipage}[t]{0.48\linewidth}
    \includegraphics[width=\linewidth]{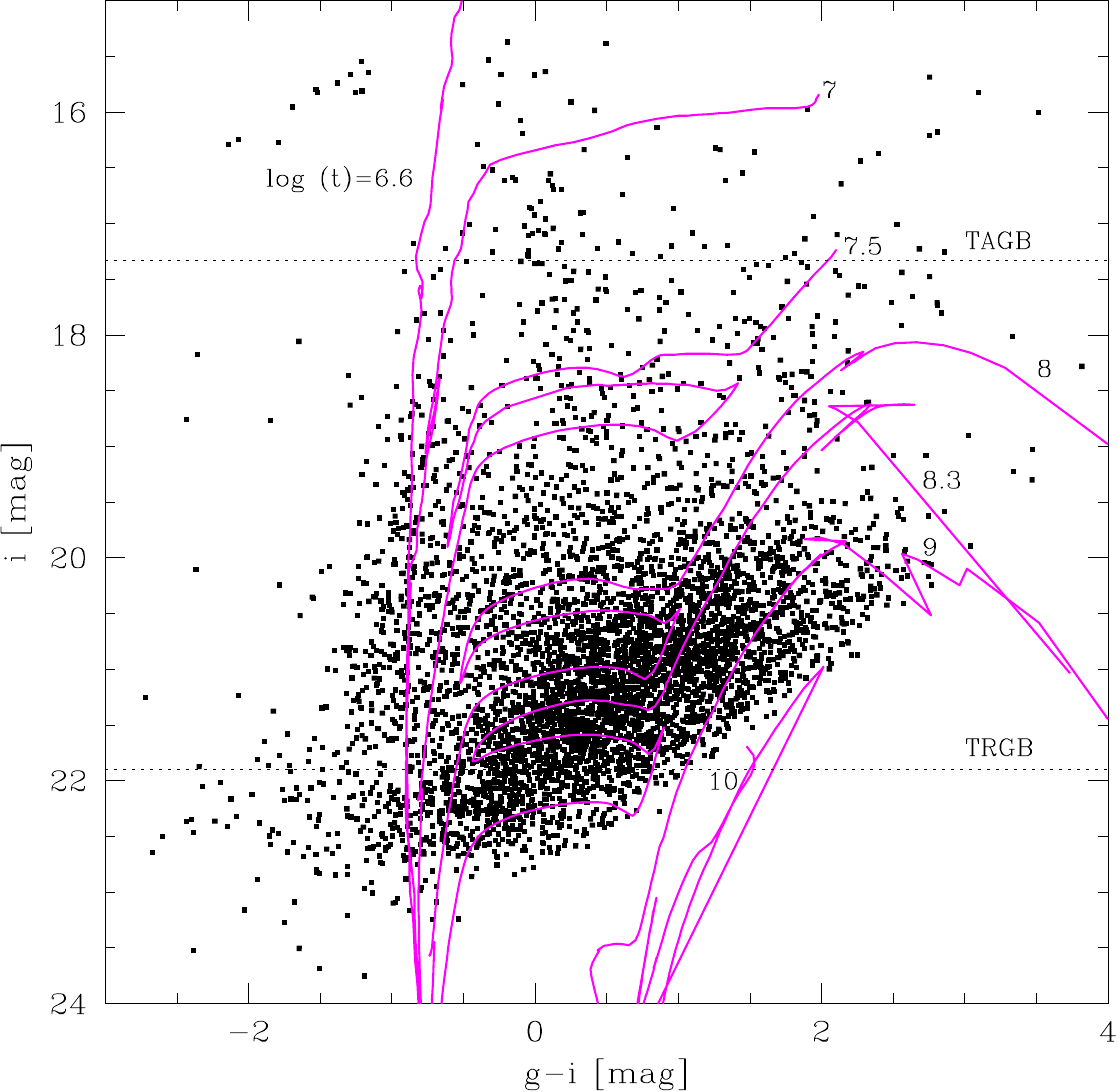}
\end{minipage}

\vspace{0.5em}

\begin{minipage}[t]{0.48\linewidth}
    \includegraphics[width=\linewidth]{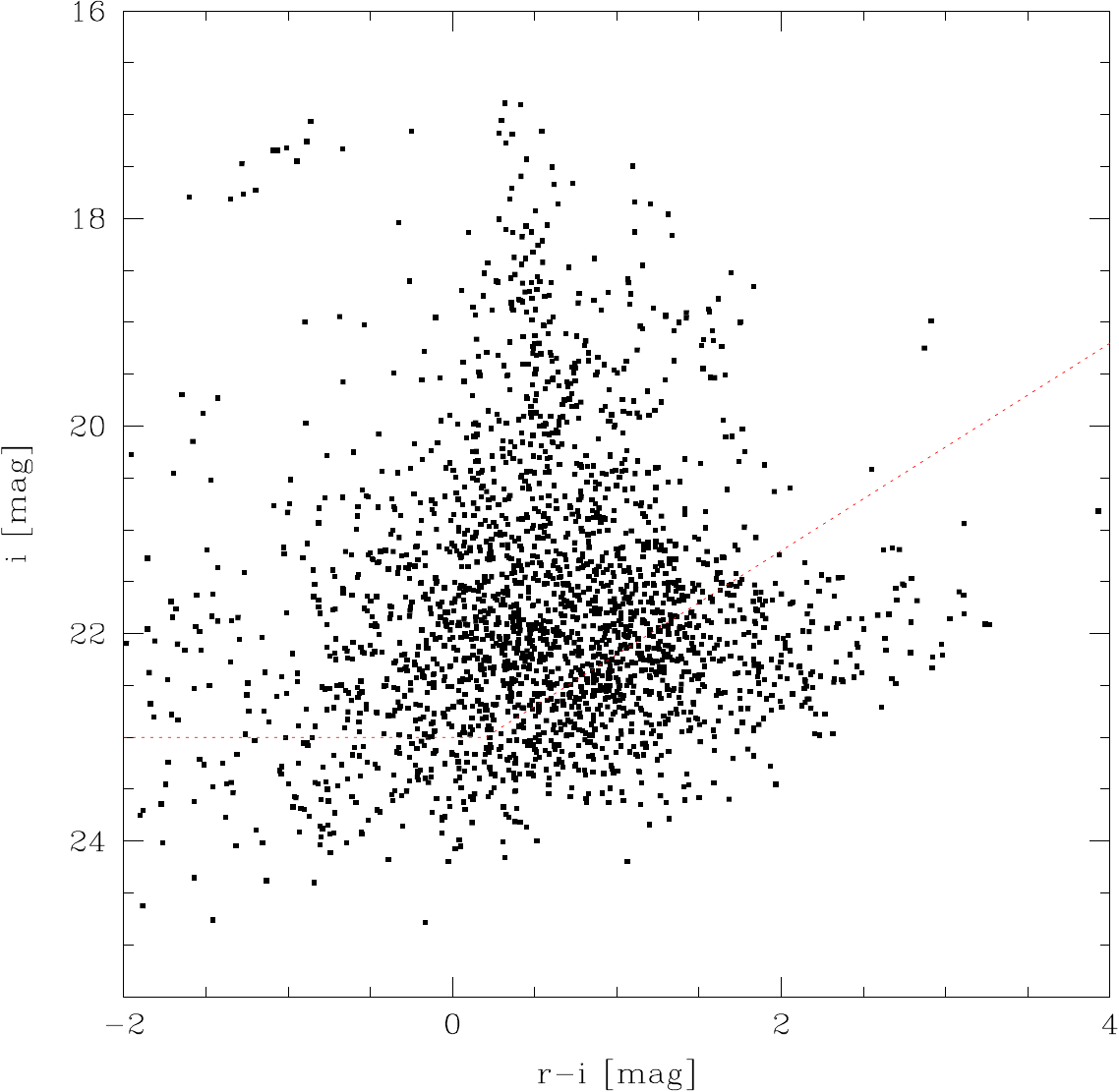}
\end{minipage}
\hfill
\begin{minipage}[t]{0.48\linewidth}
    \includegraphics[width=\linewidth]{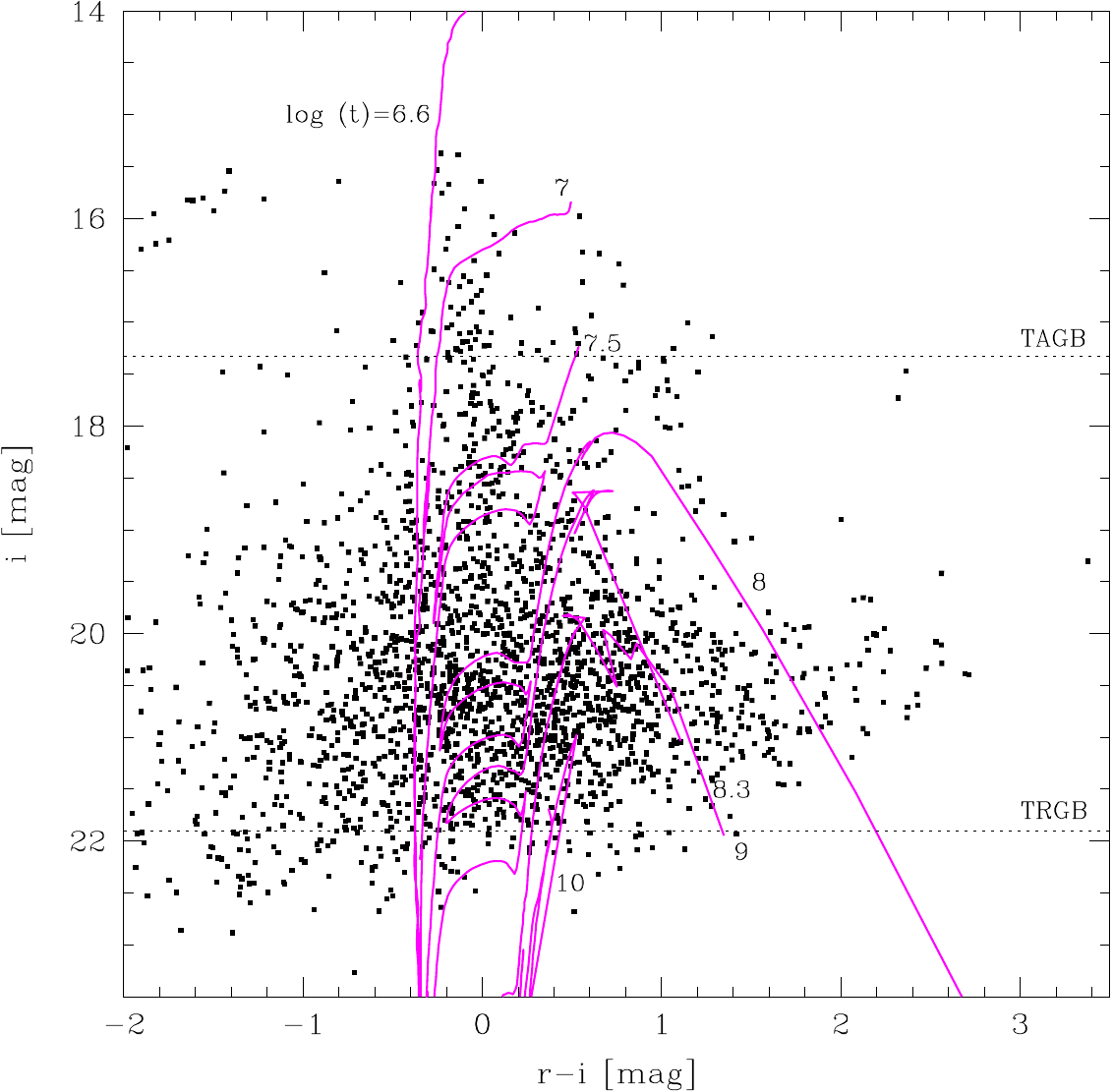}
\end{minipage}
\caption{Color--magnitude diagrams of IC\,10 from INO340 observations. \textit{Top:} $i$ versus $g-i$ CMD without (left) and with (right) extinction correction from \citet{Sanna08}. \textit{Bottom:} $i$ versus $r-i$ CMD without (left) and with (right) extinction correction. The 50\% completeness limits are shown as horizontal red dotted lines. Padova isochrones in magenta cover ages $\log(t/{\rm yr}) = 6.6$--10, computed for $\mu = 24.51$~mag and $Z = 0.0008$. The positions of the TAGB and the TRGB are also indicated in the right panels.}
\label{fig:cmd}
\end{figure*}

Figure~\ref{fig:cmd} shows the $i$ versus $g-i$ and $i$ versus $r-i$ color--magnitude diagrams (CMDs), before and after extinction correction. The low Galactic latitude of IC\,10 ($\ell = 118\fdg9$, $b = -3\fdg3$) results in substantial foreground extinction and has contributed to the wide range of published distance and reddening estimates. Reported values span E(B$-$V) = 0.4\,mag \citep{deVaucouleurs78} to 1.7--2.0\,mag \citep{YangSkillman93}, with distances ranging from 240 to 955\,kpc. Measurements have used the TRGB \citep[e.g.,][]{Sakai99, Sanna08, Kim09, Annibali26}, carbon stars \citep[e.g.,][]{Demers04, DellAgli18}, and classical Cepheids \citep[e.g.,][]{Wilson96, Saha96}. We adopt the HST-based values of E(B$-$V) = $0.78 \pm 0.06$\,mag and distance modulus $\mu = 24.51 \pm 0.08$\,mag ($D \sim 798$\,kpc) from \citet{Sanna08}. For comparison, \citet{Kim09} reported E(B$-$V) = $0.98 \pm 0.06$\,mag and $\mu = 24.27 \pm 0.03 \pm 0.18$\,mag ($D = 715$\,kpc), while the more recent Euclid observations give E(B$-$V) $\sim 0.65$\,mag and $D = 762 \pm 20$\,kpc \citep{Annibali26}. The HST/ACS F814W filter used by \citet{Sanna08} closely matches the Cousins $I$ band and can be transformed to the SDSS $i$ system \citep{Jordi06}; the wider Euclid $I_E$ filter requires more complex SED-dependent corrections. With the adopted extinction correction, the TRGB is located at $i \approx 21$\,mag.

We do not apply the individual reddening values from the two-dimensional SFD98 map \citep{SFD98}, since these values do not produce a satisfactory match between the isochrones and the observed stellar sequences and blur the CMD \citep{Gholami25}. The map is based on dust emission under diffuse Galactic ISM conditions, which may not represent the warmer dust and stronger radiation field along the IC\,10 sightline. Moreover, the internal extinction of IC\,10 cannot be reliably assigned to individual stars without information on their positions relative to the dust. We therefore adopt a constant reddening value.

The extinction-corrected CMDs in Fig.~\ref{fig:cmd} are compared with Padova isochrones \citep{Marigo17}, calculated for $Z = 0.0008$ \citep{TikhonovGalazutdinova12} and $\mu = 24.51$\,mag, over the age range $\log(t/{\rm yr}) = 6.6$--10. The models reproduce the main observed stellar sequences, including the red AGB branch and bright blue supergiants. Their treatment of pulsation, mass loss, and circumstellar dust also produces the bending of the isochrones toward redder colors and fainter optical magnitudes as the dust envelopes become optically thick.

The $i$ versus $r-i$ CMD probes populations from $\sim 10$\,Gyr to a few Myr, whereas the oldest populations are not detected in the $i$ versus $g-i$ CMD because of the high extinction in the $g$ band ($A_g \sim 2.91$\,mag). Low-mass AGB stars are also more susceptible to circumstellar obscuration, making their optical detection challenging. The classical AGB limit, estimated from the core mass--luminosity relation for a Chandrasekhar core mass ($M_{\rm bol} = -7.1$\,mag), corresponds to the peak of the $\sim 34$\,Myr isochrone at $i = 17.33$\,mag. AGB stars can exceed this limit during thermal pulses or through hot bottom burning \citep{Zijlstra96}. Together, the CMDs and completeness limits demonstrate the capability of INO340 to detect evolved stellar populations in nearby galaxies. In addition to AGB and RSG stars, the telescope can observe luminous tracers such as classical Cepheids ($M_i \sim -2.5$ to $-6.5$\,mag; \citealt{FreedmanMadore2010}), Wolf--Rayet stars \citep{Crowther2007}, blue supergiants \citep{Kudritzki2003}, and eclipsing binaries \citep{Pietrzynski2019}. These populations provide complementary constraints on distances, stellar evolution, and galaxy formation \citep{Javadi11, Javadi2017}.

This study demonstrates the capability of INO340 for resolved stellar population studies in nearby galaxies. Ongoing surveys targeting LPVs and Cepheids will provide further applications of these observations.

\subsection{Observation of GRB 251013C}
\label{sec:grb}

Rapid optical follow-up of transient events, including gamma-ray bursts (GRBs), supernovae, and kilonovae, is an important scientific application of INO340. Its
geographic location offers a unique opportunity to fill critical gaps in the global
observational network, particularly where access to large optical telescopes is
limited, enabling continuous monitoring and timely response to alerts from a wide
range of transient phenomena. This capability will become increasingly valuable with forthcoming surveys such as the Vera C. Rubin Observatory Legacy Survey of Space and Time (LSST), expected to detect $\sim 10{,}000$ Type Ia supernovae per year \citep{LSSTDarkEnergyScience:2022oih}.

GRBs, the most energetic explosions in the Universe, release an
isotropic-equivalent energy of $\sim 10^{51}$--$10^{54}$\,erg in
$\gamma$-rays, with prompt emission lasting from seconds to several
minutes, and are followed by afterglow emission across the entire
electromagnetic (EM) spectrum. In the standard scenario, long and
short GRBs \citep{1993ApJ...413L.101K} arise from the collapse of
massive stars \citep{MacFadyenWoosley99, 2006ARA&A..44..507W} and
from compact binary mergers \citep{2014ARA&A..52...43B},
respectively, the latter also producing gravitational waves and
kilonovae \citep{LIGOScientific:2018hze, Valenti:2017ngx}.
The central engine, jet composition, and radiation mechanisms
remain open questions \citep{Piran:2004ba, 2018pgrb.book.....Z,
Hashemi:2024nmh}.

Optical afterglow observations probe synchrotron emission from
relativistic external shocks and provide information on the jet,
circumburst environment, and host-galaxy extinction. Coordinated
observations with space-based high-energy facilities and ground-based
telescopes, facilitated by the Gamma-ray Coordinates Network
(GCN; \citealt{2024AAS...24335919S}), are therefore essential.
Optical afterglows commonly follow a power-law decay,
$F(t)\propto t^{-\alpha}$, with typical temporal indices of
0.4--1.5, which means that the magnitude changes as
$m(t_2)=m(t_1)+2.5\alpha\log(t_2/t_1)$ \citep{Li:2017skt}.
Early observations, particularly during the first 1--3 days,
are therefore crucial for characterizing their evolution.
Mid-size telescopes such as INO340 can contribute to this
coverage and extend observations to later epochs for
sufficiently bright events.

\begin{figure*}[ht]
    \centering
    \includegraphics[width=0.32\linewidth]{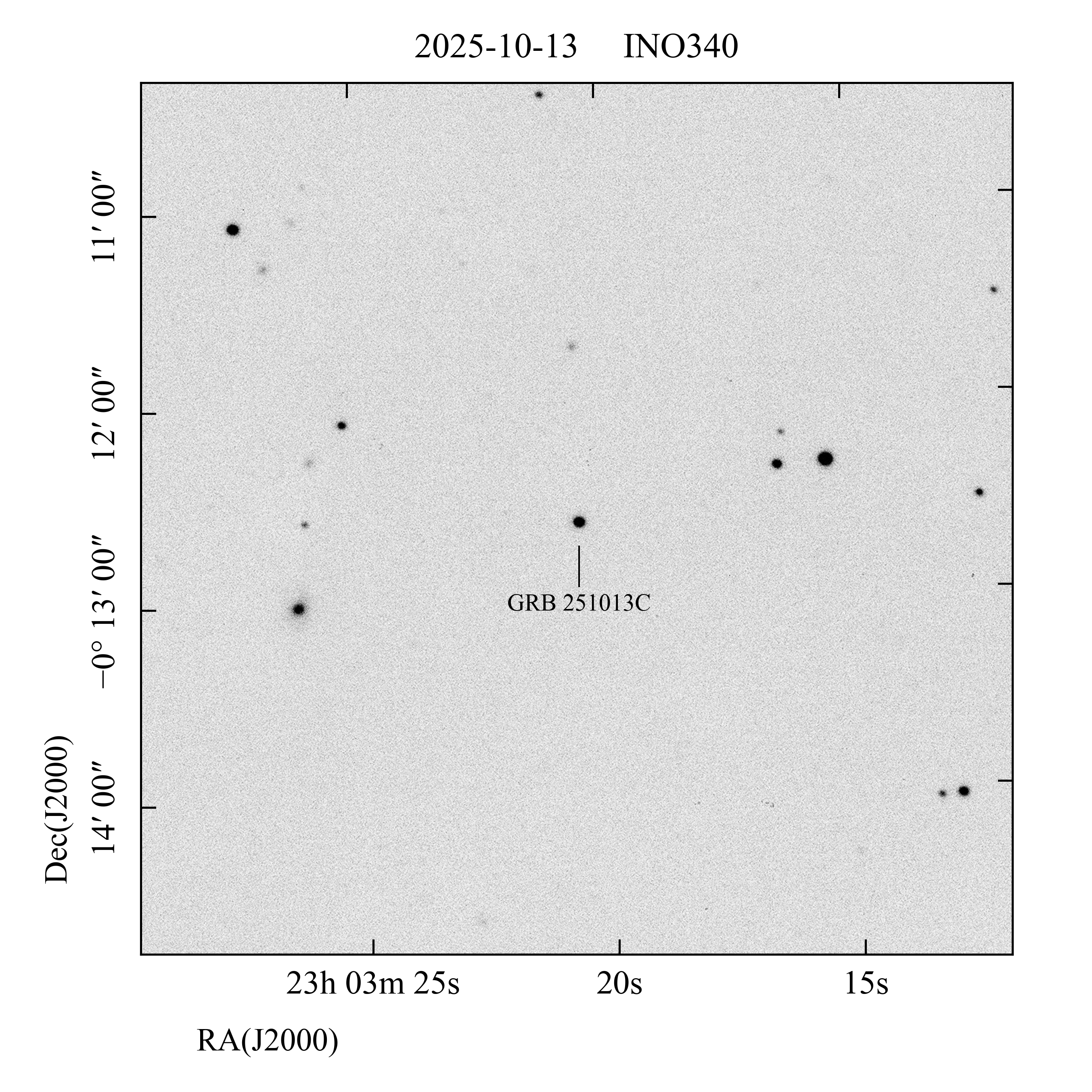}
    \includegraphics[width=0.32\linewidth]{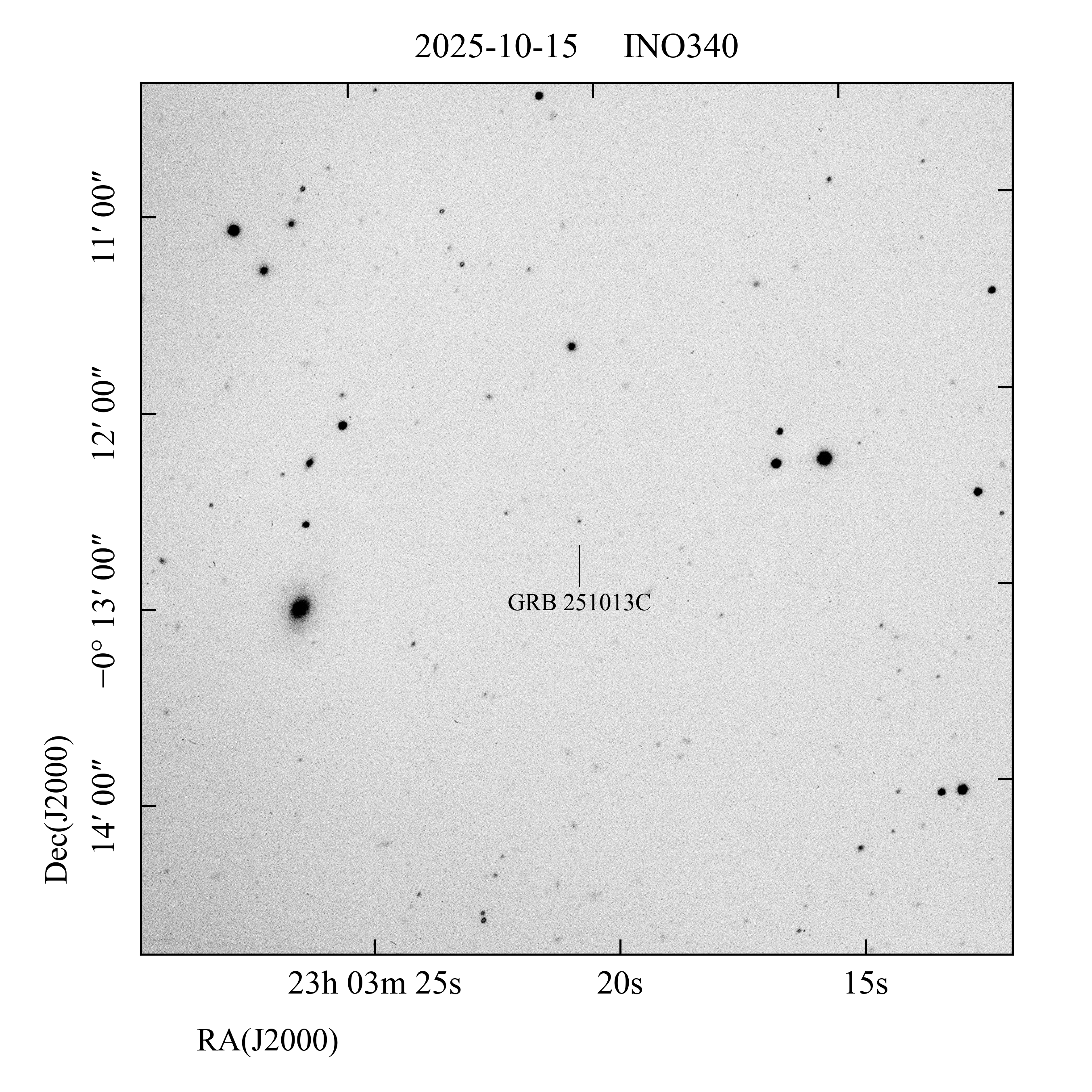}
    \includegraphics[width=0.32\linewidth]{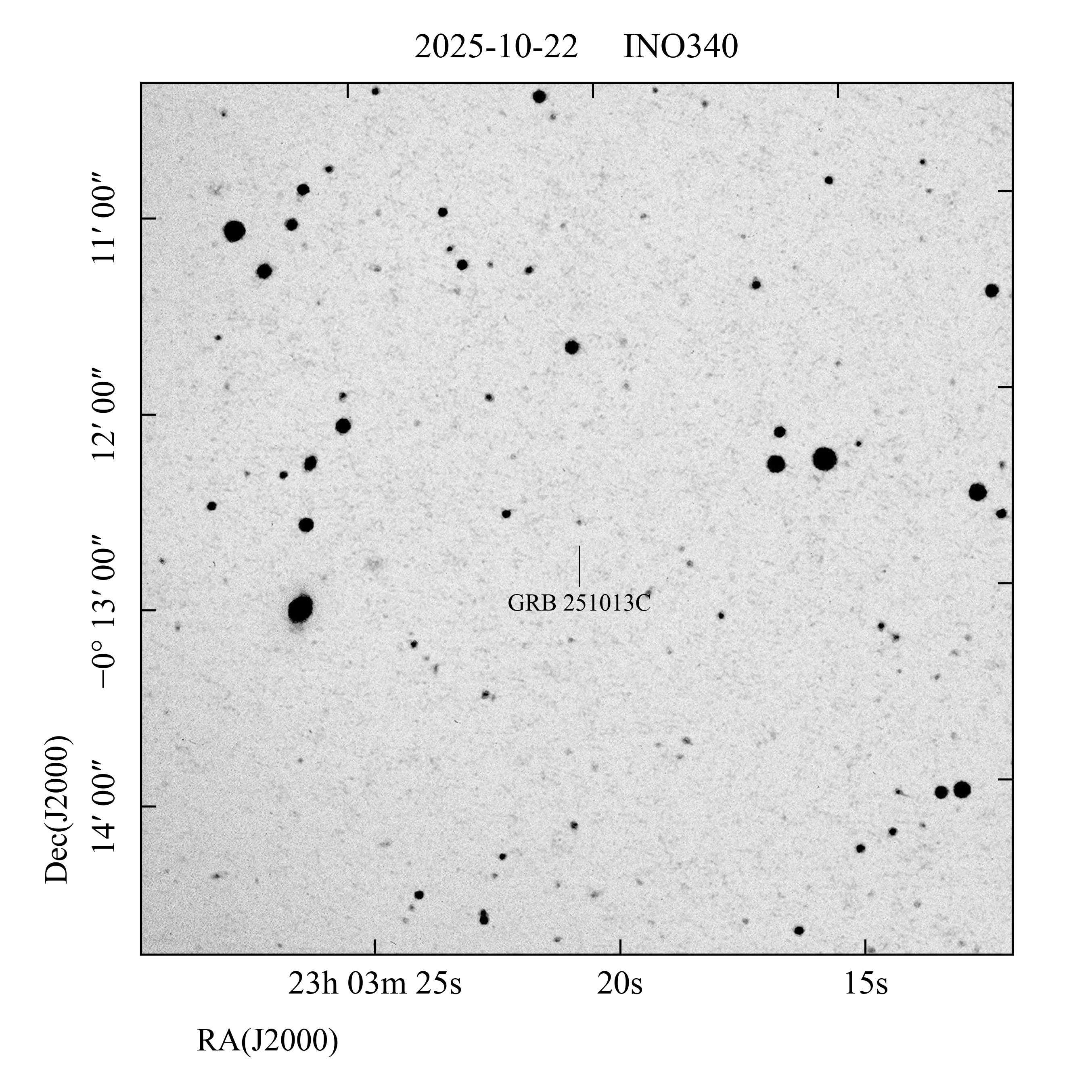}
    \caption{Optical images of GRB 251013C obtained with INO340 using the SDSS filters. \textit{Left}: $r$-band image with a 30\,s exposure, obtained 3.2\,h after the trigger on 2025 October 13. \textit{Middle}: $r$-band image with a 300\,s exposure, obtained $\sim2$ days after the trigger. \textit{Right}: $i$-band image with a total exposure time of 36\,min, obtained $\sim9$ days after the trigger.}
    \label{fig:GRBIMG}
\end{figure*}

Here we present optical follow-up observations of the long-duration GRB\,251013C (Fig.~\ref{fig:GRBIMG}). The burst was detected by Fermi/GBM on 2025 October 13 at 17:39:41 UT \citep{Fermi-GBM_2025_GRB251013C} and subsequently observed by SVOM and \textit{Swift}/XRT. A redshift of $z = 0.57$ was reported by the Nordic Optical Telescope (NOT) from spectroscopy \citep{2025GCN.42227....1M}. INO340 observations were obtained in the SDSS $g$, $r$, and $i$ filters on October 13, 15, and 22 and November 5, 2025 (UT). The afterglow position was measured at R.A. $=23^{\rm h}03^{\rm m}20\fs56$, Dec. $=-00\arcdeg12\arcmin37\farcs1$ (J2000), and reported in GCN Circular 42492 \citep{2025GCN.42492....1I}.

The observing campaign began 10,614\,s after the trigger and continued through 187,595\,s ($\sim$2.17 days) post-trigger, covering October 13--15. Additional $i$-band observations were obtained approximately 9 and 23 days after the trigger. Photometric calibration used isolated, unsaturated Pan-STARRS DR1 sources within $3\arcmin$ of the afterglow. The absolute calibration has systematic uncertainties of 0.025\,mag in $g$ and $r$, and 0.045\,mag in $i$, common to all epochs within a night. Image stacking was used for the faint late-time observations, reaching $i = 22.38 \pm 0.20$\,mag on November 5 with a total exposure time of 68\,min.

\begin{figure*}[ht]
    \centering
    \includegraphics[width=1.0\linewidth]{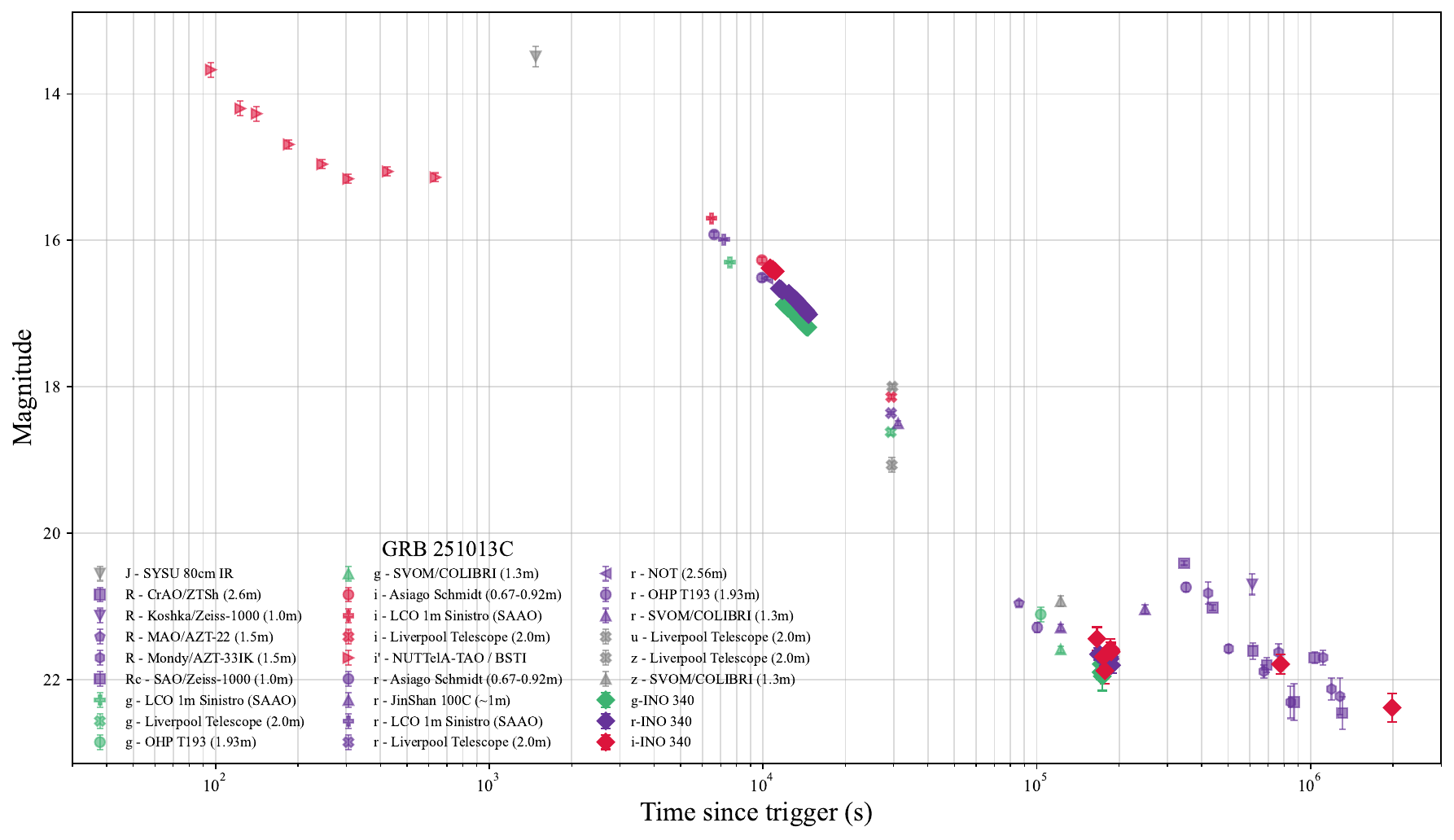}
    \caption{Light curve of GRB\,251013C in the SDSS  $g$, $r$, and $i$ filters, showing the brightness decay from $\sim 100$~s to $\sim 10^6$~s after the trigger. The INO340 observations cover the range from $\sim 10^4$~s to $\sim 10^6$~s.}
    \label{fig:GRBLIGHT}
\end{figure*}

Figure~\ref{fig:GRBLIGHT} presents the optical light curve together
with measurements from other telescopes with apertures larger
than $\sim$1\,m, supplemented by some sub-meter facilities that
cover the very early-time afterglow. The INO340 photometry is
listed in Tables~\ref{tab1}, \ref{tab2}, and \ref{tab3}.
The afterglow faded from $i = 16.38 \pm 0.01$\,mag on the first
night to $i = 21.62 \pm 0.11$\,mag on the second night.
The corresponding changes were from $r = 16.66 \pm 0.01$ to
$r = 21.81 \pm 0.10$\,mag and from $g = 16.88 \pm 0.01$ to
$g = 21.96 \pm 0.20$\,mag.
The weighted average of the last three $g$-band exposures on
October 15 is $g = 21.83 \pm 0.05$\,mag.

\begin{figure}[ht]
    \centering
    \includegraphics[width=1.0\linewidth]{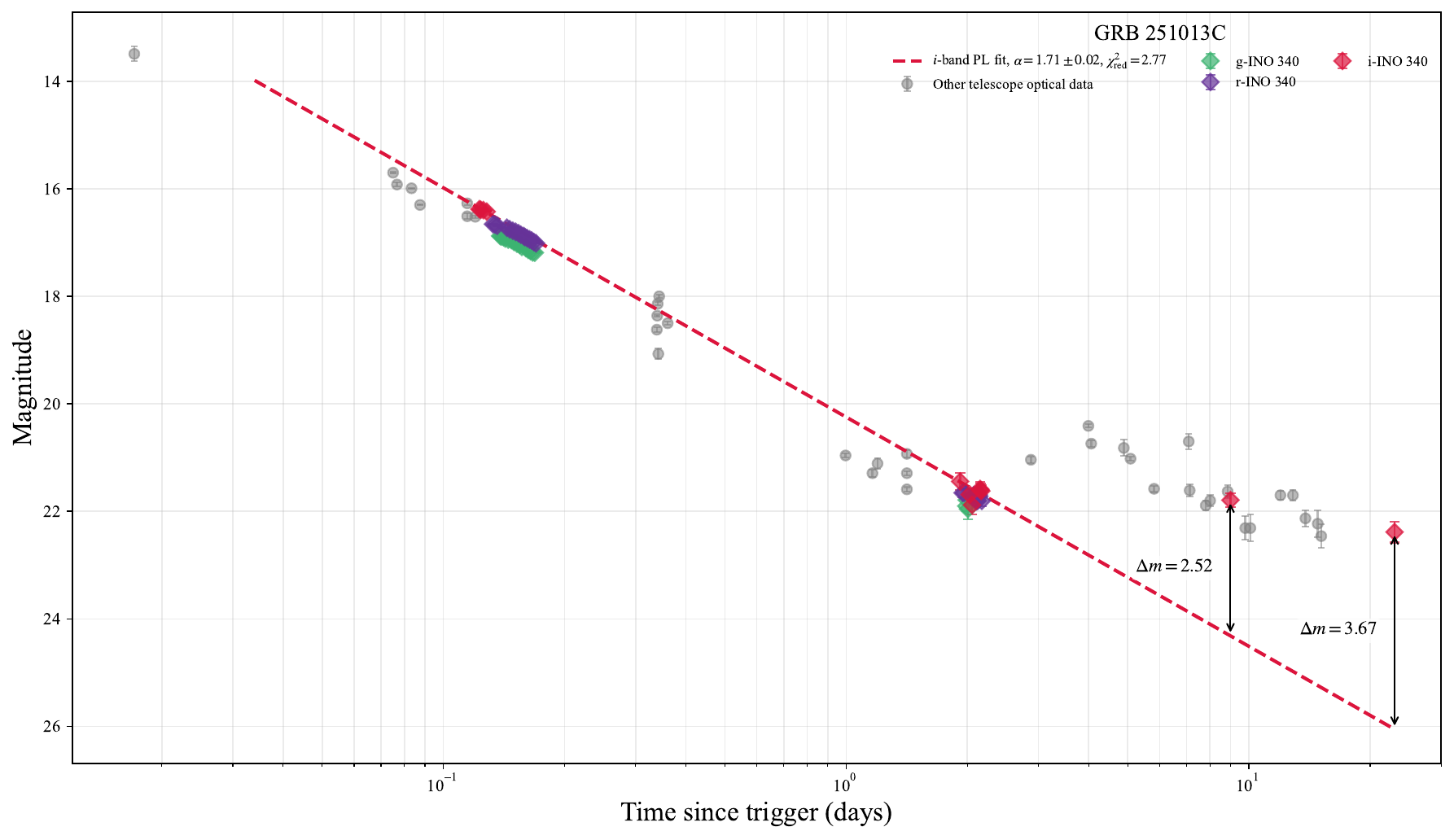}
    \caption{Variation of the brightness of GRB\,251013C, showing that the light curve does not follow a normal power-law decay $F(t)\propto t^{-\alpha}$ at later times and that an obvious re-brightening behaviour is present between 2 and 15 days after the trigger. The INO340 observations between $\sim 2$ and $\sim 9$ days are consistent with observations from other telescopes.}
    \label{GRBLIGHTresolv}
\end{figure}

The $i$-band light curve between October 13 and 15 is described by a weighted power-law fit with $\alpha = 1.71 \pm 0.02$ and $\chi^{2}_{\rm red} = 2.77$. Extrapolation of this decay predicts $i \simeq 24.30$\,mag at approximately 9 days and $i \simeq 26.10$\,mag at approximately 23 days after the trigger. Instead, the measured magnitudes are $i = 21.79 \pm 0.13$ and $i = 22.38 \pm 0.20$\,mag, respectively, corresponding to excesses of 2.52 and 3.67\,mag relative to the extrapolated decay (Fig.~\ref{GRBLIGHTresolv}). These observations indicate a re-brightening phase between 2 and 9 days, with additional bump structure extending to day 23. The re-brightening was also reported by other facilities: \citet{2025GCN.42318....1M} reported $\Delta r = 0.97$\,mag on October 16, and \citet{2025GCN.42338....1A} also reported the event. A second bump around the ninth day was reported by \citet{2025GCN.42736....1V}, consistent with our October 22 observation.

\begin{figure*}[ht]
    \centering
    \includegraphics[width=.49\linewidth]{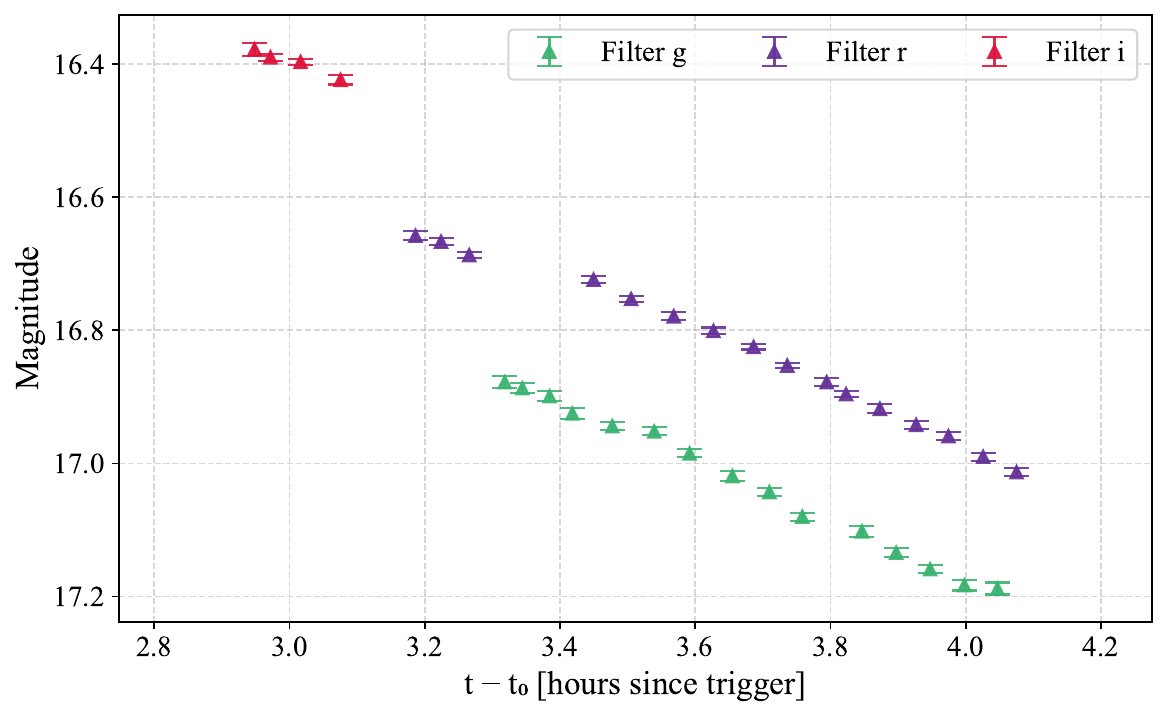}
    \includegraphics[width=0.49\linewidth]{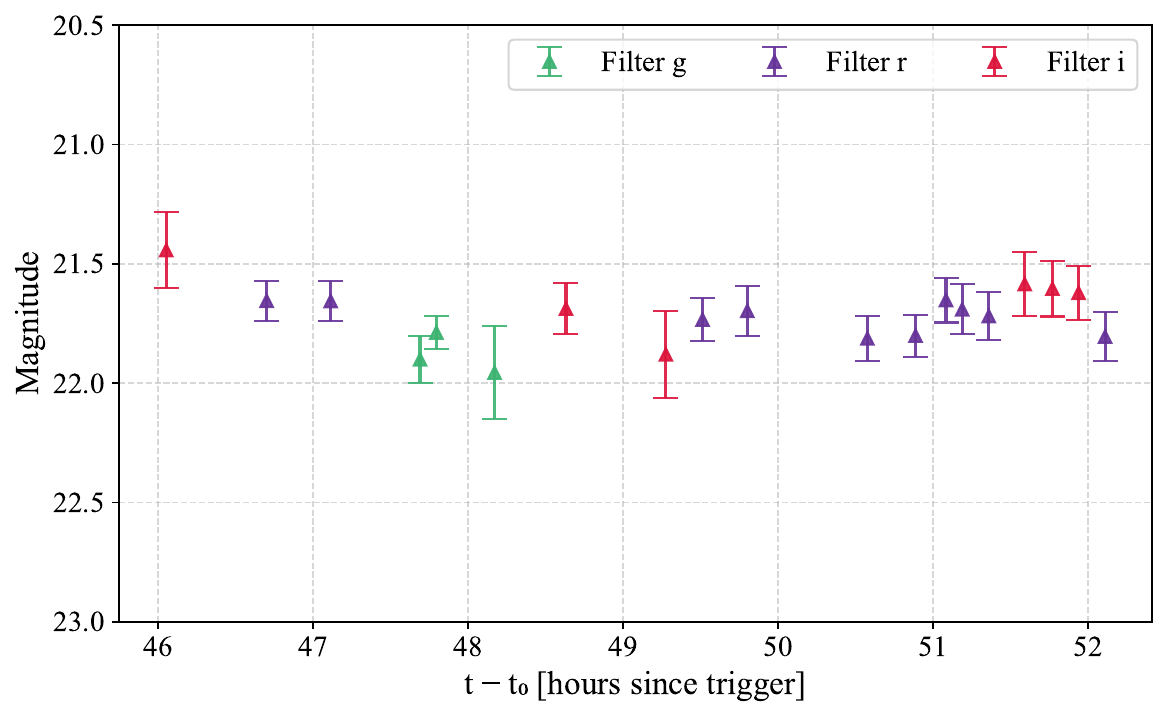}
\caption{Time-resolved photometry of GRB\,251013C in the SDSS $g$, $r$, and $i$ filters as a function of time since the trigger. \textit{Left:} early-time observations between $\sim 2.8$ and $\sim 4.1$~hours after the trigger, showing the rapid decay of the bright afterglow.  \textit{Right:} observations between $\sim 46$ and $\sim 52$~hours after the trigger, showing slowly varying brightness over the interval as a starter for the re-brightening phase discussed in the text.}
    \label{fig:hourlightcurve}
\end{figure*}

The time-resolved observations on October 13 and 15 are shown in Fig.~\ref{fig:hourlightcurve}. The first epoch, obtained approximately 2.8--4.1\,hr after the trigger, shows the rapid early decay, while the second, obtained approximately 46--52\,hr after the trigger, shows a more slowly varying brightness at the onset of the re-brightening phase. A further bump, with a maximum between 12 and 13 days, was reported by \citet{2025GCN.42736....1V} and could be associated with a supernova accompanying GRB\,251013C. The interpretation of these features will be addressed in a forthcoming paper.

Our observations extend the optical coverage of GRB\,251013C to
approximately 23 days after the trigger and demonstrate the
capability of INO340 for high-sensitivity, late-time GRB afterglow
monitoring, contributing to global efforts to understand the
physical nature and environments of long-duration GRBs.
In addition to photometric observations of GRBs with INO340,
the incorporation of medium- and high-resolution spectroscopic
and/or polarimetric observations will enable detailed
spectral/polarimetric studies alongside imaging
\citep{Li:2023hbt}.

\setlength{\tabcolsep}{3pt}

\startlongtable
\begin{deluxetable}{cccc}
\tablewidth{0pt}
\tablecaption{Observational data for GRB 251013C in \textit{i} filter 
\label{tab:description}}
\tablehead{
\colhead{Time Since Trigger (s)} &
\colhead{Exposure Time (s)} &
\colhead{Mag} &
\colhead{Mag Error}
}
\startdata
  10614   & 30                      & 16.378 & 0.01 \\
  10699   & 60                      & 16.390 & 0.005 \\
  10859   & 100                     & 16.397 & 0.005 \\
  11072   & 150                     & 16.424 & 0.007 \\
  165791  & $3\times100$            & 21.443 & 0.158 \\
  175075  & $3\times200+2\times100$ & 21.688 & 0.108 \\
  177395  & $3\times200$            & 21.880 & 0.182 \\
  185728  & $3\times200$            & 21.584 & 0.134 \\
  186372  & $3\times200$            & 21.604 & 0.117 \\
  186980  & $3\times200$            & 21.622 & 0.112 \\
  777471  & $15\times300$           & 21.791 & 0.131 \\
  1986740 & $64\times60+2\times120$             & 22.384 & 0.195 \\
\enddata
\tablecomments{\parbox{0.9\columnwidth}{%
Optical observations in the $i$ filter for GRB\,251013C with
INO340, conducted on 2025 October 13, 15, 22 and 2025 November 5 (UT),
covering the time range from $\sim10^{4}$ to $\sim2\times10^{6}$\,s since
the trigger.}}
\end{deluxetable}\label{tab1}

\startlongtable
 \begin{deluxetable}{cccc} 
\tablewidth{0pt}
\tablecaption{Observational data for GRB 251013C in \textit{g} filter \label{tab:g_data}}
\tablehead{
\colhead{Time Since Trigger (s)} &
\colhead{Exposure Time (s)} &
\colhead{Mag} &
\colhead{Mag Error}
}
\startdata
  11946 & 30  & 16.878 & 0.009 \\
  12040 & 60  & 16.888 & 0.008 \\
  12185 & 100 & 16.899 & 0.007 \\
  12306 & 60  & 16.925 & 0.008 \\
  12519 & 60  & 16.944 & 0.006 \\
  12742 & 60  & 16.952 & 0.006 \\
  12930 & 60  & 16.985 & 0.006 \\
  13158 & 60  & 17.019 & 0.007 \\
  13355 & 60  & 17.043 & 0.006 \\
  13530 & 60  & 17.080 & 0.006 \\
  13848 & 60  & 17.102 & 0.008 \\
  14030 & 60  & 17.134 & 0.007 \\
  14211 & 60  & 17.158 & 0.006 \\
  14393 & 60  & 17.183 & 0.008 \\
  14569 & 60  & 17.188 & 0.009 \\
 171686 & 200 & 21.900 & 0.098 \\
 172064 & 300 & 21.788 & 0.069 \\
 173415 & 100 & 21.956 & 0.196 \\
\enddata
\tablecomments{\parbox{0.9\columnwidth}{%
Optical observations of GRB\,251013C in the $g$ filter with
INO340, conducted on  2025 October 13 and 15, covering the time range from  $\sim10^{4}$s to $\sim 2\times 10^{5}$s since the trigger.}}
\end{deluxetable}\label{tab2}

\startlongtable 
\begin{deluxetable}{cccc} 
\tablewidth{0pt}
\tablecaption{Observational data for GRB 251013C in \textit{r} filter \label{tab:description_r}}
\tablehead{
\colhead{Time Since Trigger (s)} &
\colhead{Exposure Time (s)} &
\colhead{Mag} &
\colhead{Mag Error}
}
\startdata
  11471 & 30                      & 16.658 & 0.007 \\
  11607 & 60                      & 16.667 & 0.006 \\
  11757 & 100                     & 16.687 & 0.005 \\
  12419 & 60                      & 16.724 & 0.005 \\
  12619 & 60                      & 16.753 & 0.005 \\
  12846 & 60                      & 16.779 & 0.006 \\
  13057 & 60                      & 16.801 & 0.006 \\
  13271 & 60                      & 16.825 & 0.004 \\
  13450 & 60                      & 16.853 & 0.005 \\
  13660 & 60                      & 16.878 & 0.006 \\
  13763 & 60                      & 16.896 & 0.005 \\
  13943 & 60                      & 16.918 & 0.007 \\
  14136 & 60                      & 16.942 & 0.006 \\
  14308 & 60                      & 16.959 & 0.006 \\
  14493 & 60                      & 16.990 & 0.006 \\
  14671 & 60                      & 17.013 & 0.006 \\
 168123 & $3\times200$            & 21.655 & 0.083 \\
 169610 & $4\times200$            & 21.656 & 0.082 \\
 178247 & $1\times200+2\times100$ & 21.734 & 0.090 \\
 179287 & $3\times200$            & 21.697 & 0.104 \\
 182076 & $3\times200$            & 21.813 & 0.095 \\
 183193 & $1\times200+3\times100$ & 21.801 & 0.088 \\
 183901 & $1\times200+2\times100$ & 21.652 & 0.094 \\
 184277 & $4\times100$            & 21.691 & 0.105 \\
 184895 & $4\times100$            & 21.719 & 0.099 \\
 187595 & $2\times200$            & 21.805 & 0.103 \\
\enddata
\tablecomments{\parbox{0.9\columnwidth}{%
Optical observations of GRB\,251013C in the $r$ filter
withINO340. The observations were performed from
2025 October 13 to 15 (UT).}}
\end{deluxetable}\label{tab3}

\section*{Summary and Conclusions}
\label{sec:sec11}

The commissioning of the INO340 telescope marks the successful transition of the Iranian National Observatory from a decade-long construction effort into a working, science-producing facility, the first home-grown, large-aperture, research-class telescope in Iran. Every major subsystem exercised during this campaign performed at or near its design specification: the Alt-Az mount delivers sub-arcsecond pointing repeatability and stable tracking across a wide range of slew velocities; the active optics system, spanning the M1 pneumatic mirror cell and the M2 hexapod, corrects low-order aberrations within its design bandwidth; and the enclosure, coating plant, and control architecture (INOCS) operate as an integrated system. Most importantly, the delivered image quality is now limited by atmospheric seeing rather than by the telescope itself, the benchmark that matters most for a facility of this class.

The three pilot science programs presented here are not token demonstrations. The PSR~J2215+5135 light curve stands directly alongside WHT and GTC data and extends their orbital phase coverage; the IC\,10 photometry reaches depths sufficient to resolve the AGB and RSG populations that trace the galaxy's star formation history; and the GRB~251013C campaign shows that INO340 can sustain multi-epoch, multi-filter follow-up of a fast-fading transient from hours to more than a week post-trigger, capturing real astrophysical structure (the re-brightening) that only a handful of other facilities also recovered. This is a telescope already doing the science it was built for.

At the same time, these are explicitly commissioning-phase results, and several elements remain open. The active optics correction, while functional, had not been fully optimized during the epochs analyzed here, and incremental improvements made since are reported above. 
 The present campaign focused on photometric observations; spectroscopy, wider-field imaging, and more advanced instrumentation - most notably the planned multi-slit spectrograph, which will substantially extend INO340's reach into fainter targets and spectroscopic science - remain future upgrades rather than current capabilities. Closing these gaps is the clear next phase of the project.

Taken together, the results reported here demonstrate that INO340 has cleared the central hurdle of commissioning: it is a telescope whose performance is set by the sky, not by its own hardware. With its optics, mount, and control systems validated and its early science output already competitive with that of established facilities, INO340 is positioned to become a sustained contributor to time-domain astronomy, resolved stellar populations, and transient follow-up, filling a longitudinal gap in the global $3$--$4$\,m telescope network that has, until now, gone largely unaddressed.

\section*{Acknowledgments}
The Iranian National Observatory has been more than two decades in the making, from the site-selection campaigns of the early 2000s through design, construction, and the commissioning work presented in this paper. Over that time the project has depended on the sustained effort of a large number of individuals and institutions, working under circumstances that were often far from straightforward. We thank all those who contributed to the observatory's development at the local, national, and international level, including site personnel, engineering and technical staff, institutional collaborators, and the many individuals whose work over the years does not appear as formal authorship but was nonetheless essential to bringing INO340 to first light and through commissioning. Their contributions, sustained across two decades, made this facility possible.

\counterwithin{figure}{section}
\counterwithin{table}{section}

\appendix \section{Supplementary Material}
\label{sec:appnx1}

\begin{figure*}
\centering
\includegraphics[width=\linewidth]{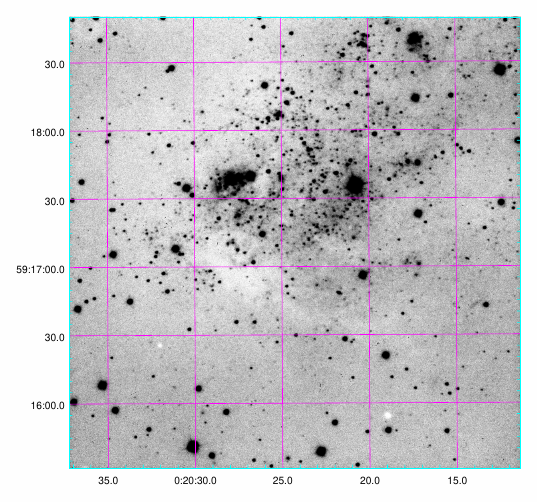}
\caption{$g$-band image of IC\,10 obtained with the INO340 telescope on 2025 September 11.}
	\label{fig:ino_ic10_g}
\end{figure*}

\begin{figure*}
\centering
\includegraphics[width=\linewidth]{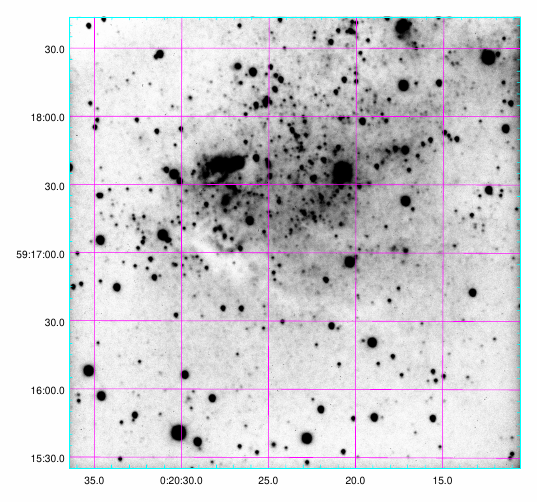}
\caption{$r$-band image of IC\,10 obtained with the INO340 telescope on 2025 September 11.}
	\label{fig:ino_ic10_r}
\end{figure*}

The $g$- and $r$-band images of IC\,10 obtained on 2025 September 11 are shown in Figs.~\ref{fig:ino_ic10_g} and \ref{fig:ino_ic10_r}, respectively.

\bibliographystyle{aasjournal}
\bibliography{INO_paper}

\end{document}